\documentclass[twocolumn,superscriptaddress,amsmath, amssymb, amsfonts,preprintnumbers,aps,prd,longbibliography,nofootinbib]{revtex4-2}

\renewcommand{\sec}[1]{\textit{#1. --- }}

\usepackage{graphicx}
\usepackage[dvipsnames]{xcolor}
\usepackage{dcolumn}
\usepackage{bm}
 \usepackage{amstext}
 \usepackage{amssymb}
\usepackage{subcaption}
 \usepackage{amsmath}
 \usepackage{color}
 \usepackage{bbold}
 \usepackage{delimset} 
\usepackage[colorlinks=true]{hyperref}
\usepackage{orcidlink}
\usepackage{float}

\newcommand{\CricArrowRight}[1]{%
    \setlength{\@SizeOfCirc}{\maxof{\widthof{#1}}{\heightof{#1}}}%
    \tikz [x=1.0ex,y=1.0ex,line width=.15ex, draw=blue]%
        \draw [->,anchor=center]%
            node (0,0) {#1}%
            (0,1.2\@SizeOfCirc) arc (85:-240:1.2\@SizeOfCirc);%
}%

\usetikzlibrary{decorations.pathmorphing}
\usetikzlibrary{decorations.markings}
\usetikzlibrary{positioning, shapes, snakes, arrows}
 \usepackage{tikz-feynman}

\tikzset{ 
	graviton/.style={line width=.8pt, -latex,decorate, decoration={snake, segment length=4pt,amplitude=1pt, pre length=.1cm, post length=.25cm}},
	worldline/.style={gray, line width=1pt},
	worldlineBold/.style={black, line width=.6pt},
        background/.style={black,dotted,line width=1pt},
	zUndirected/.style={line width=1pt},
	zParticle/.style={line width=1pt,postaction={decorate},decoration={markings,mark=at position .5 with {\arrow[xshift=3.5pt,#1]{latex}}}},
	zParticleF/.style={line width=1pt,postaction={decorate}},
	cscalar/.style={line width=1pt,postaction={decorate},decoration={markings,mark=at position .6 with {\arrow[#1]{latex}}}},
	cscalar2/.style={line width=1pt,postaction={decorate},decoration={markings,mark=at position .8 with {\arrow[#1]{latex}}}},
	photon/.style={line width =.8pt, decorate, decoration={snake, segment length=3pt, amplitude=1.2pt,  pre length=.1cm, post length=.1cm}},
	 mid arrow/.style={postaction={decorate,decoration={
        markings,
        mark=at position .5 with {\arrow[#1]{latex}}}}} ,
        worlddot/.style={dotted, line width=.8pt},
	worlddot2/.style={dotted, line width=1pt}   }

\DeclareFontFamily{OT1}{pzc}{}
\DeclareFontShape{OT1}{pzc}{m}{it}{<-> s * [1.350] pzcmi7t}{}
\DeclareMathAlphabet{\mathpzc}{OT1}{pzc}{m}{it}

\def\eps{\epsilon}

\def\d{\mathrm{d}}

\renewcommand{\i}{\ensuremath{\mathrm{i}}}

\def\dd{\delta\!\!\!{}^-\!}

\def\d{\mathrm{d}}
\def\eps{\epsilon}

\def\Li{\text{Li}}

\def\nn{\nonumber}

\def\eqn#1{Eq.~\eqref{#1}}

\def\Fig#1{Fig.~{\ref{#1}}}

\def\rcite#1{ref.~\cite{#1}}

\newcommand{\be}{\begin{equation}}
\newcommand{\ee}{\end{equation}}
\newcommand{\ba}{\begin{align}}
\newcommand{\ea}{\end{align}}
\ifx\genfrac\sdflkaj\else\fi
\newcommand{\sfrac}[2]{{\textstyle\frac{#1}{#2}}}

\newcommand{\mO}{\mathcal{O}}
\newcommand{\mn}{{\mu\nu}}
\newcommand{\rs}{{\rho\sigma}}

\newcommand*{\vct}[1]{\boldsymbol{#1}}

\newcommand{\I}{\mathrm{i}}
\newcommand{\euler}{\mathrm{e}}
\newcommand{\iO}{\I 0^{+}}

\newcommand{\bperp}[1]{\vct{#1}_{\perp}}
\newcommand{\hatt}{{\vphantom{t}\smash[t]{\skew{2}\hat{\smash[t]{t}\text{\rule{0pt}{1.25ex}}}}}}
\newcommand{\mP}{\mathcal{P}}
\newcommand{\mV}{\mathcal{V}}
\newcommand{\mF}{\mathcal{F}}
\newcommand{\mascheroni}{\gamma_{\rm E}}

\usetikzlibrary{calc,arrows.meta,backgrounds,decorations.pathreplacing}
\pgfdeclarelayer{foreground}
\pgfsetlayers{background,main,foreground}
\tikzset{
  photonTest/.style={line width=.8pt, decorate,
    decoration={snake, segment length=5pt, amplitude=1.4pt, pre length=0cm, post length=0cm}},
  photonTestDirected/.style={line width=.8pt, decorate,
    decoration={snake, segment length=5pt, amplitude=1.4pt, pre length=0cm, post length=.1cm}},
  gravitonArrow/.style={decorate,
    decoration={markings, mark=at position 1 with {\arrow[xshift=1pt]{Triangle[length=5pt,width=4pt]}}}}}

\newcommand{\drawShockwave}[2]{
  \draw [black, line width=.6pt, decoration={ticks, segment length=2.8pt, amplitude=1pt}, decorate] (#1) -- (#2) ;}
\newcommand{\drawGravitonLine}[2]{\draw [photonTest] (#1) -- (#2) ;}
\newcommand{\drawDirectedGravitonLine}[2]{\draw [photonTestDirected] (#1) -- (#2) ; \path [gravitonArrow] (#1) -- (#2) ;}
\newcommand{\drawDottedLine}[2]{\draw [dotted, thick] (#1) -- (#2) ;}
\newcommand{\drawBHLine}[2]{\draw [zUndirected] (#1) -- (#2) ;}
\newcommand{\drawDirectedBHLine}[2]{\draw [zParticle] (#1) -- (#2) ;}

\newcommand{\drawCurvedGravitonLine}[5][1.5]{\draw [photonTest] (#2) to[in=#5,out=#4,looseness=#1] (#3) ;}
\newcommand{\drawCurvedDirectedGravitonLine}[5][1.5]{
  \draw [photonTestDirected] (#2) to[in=#5,out=#4,looseness=#1] (#3) ;
  \path [gravitonArrow] (#2) to[in=#5,out=#4,looseness=#1] (#3) ;}
\newcommand{\drawPerturbativeVertex}[1]{
  \begin{pgfonlayer}{foreground}\draw [fill=black, thick] (#1) circle (.044cm);\end{pgfonlayer}}
\newcommand{\drawSecondaryVertex}[1]{
  \begin{pgfonlayer}{foreground}
    \draw [fill=white, thick] (#1) circle (.12cm);
    \draw [thick] ($(#1)+(-.088,-.088)$) -- ($(#1)+(.088,.088)$);
    \draw [thick] ($(#1)+(-.088,.088)$) -- ($(#1)+(.088,-.088)$);
  \end{pgfonlayer}}

\newcommand{\drawSigmaBlob}[2][.32cm]{
  \begin{pgfonlayer}{foreground}\draw [fill=white, thick] (#2) circle (#1);
  \node at (#2) {\footnotesize $\I\Sigma$};\end{pgfonlayer}}

\begin{document}
\preprint{HU-EP-26/43-RTG}

\title{
Exact Gravitational Bremsstrahlung of a High-Energy \\ Massless--Massive
Particle Collision \\ [0.5cm]
}

\author{Lara Bohnenblust\,\orcidlink{} }
\affiliation{%
Institut f\"ur Physik, Humboldt-Universit\"at zu Berlin,
10099 Berlin, Germany
} \affiliation{Max-Planck-Institut f\"ur Gravitationsphysik (Albert-Einstein-Institut), 14476 Potsdam, Germany}

\author{Carl Jordan Eriksen\,\orcidlink{0009-0001-7507-5037}}
\affiliation{%
Institut f\"ur Physik, Humboldt-Universit\"at zu Berlin,
10099 Berlin, Germany
}

\author{Jitze Hoogeveen\,\orcidlink{}}
\affiliation{%
Institut f\"ur Physik, Humboldt-Universit\"at zu Berlin,
10099 Berlin, Germany
}

\author{Gustav Uhre Jakobsen\,\orcidlink{0000-0001-9743-0442}}
\affiliation{%
Institut f\"ur Physik, Humboldt-Universit\"at zu Berlin,
10099 Berlin, Germany
}

 \author{Jan Plefka\,\orcidlink{0000-0003-2883-7825}}
\affiliation{%
Institut f\"ur Physik, Humboldt-Universit\"at zu Berlin,
10099 Berlin, Germany
}

\begin{abstract}

Using resummed worldline quantum field theory, we compute the classical gravitational waveform emitted by the scattering of a high-energy $E$ massless particle
off a compact body of mass $m\ll E$  exactly in Newton's
constant $G$ and at leading order in $m/E$ -- the analogue of the first-order self-force waveform. It takes
the form of a two-dimensional integral that is readily evaluated numerically after
absorbing the infrared divergence into the retarded time.
Its post-Minkowskian expansion, which we control at any order, is asymptotic with factorially
growing coefficients. Yet, it is Borel summable to the exact waveform. Finally, we compute the total radiated four-momentum of the encounter, confirming recent results for the high-energy limit of two-body scattering.

\end{abstract}

\maketitle

The increasing precision of gravitational-wave observations~\cite{LIGOScientific:2016aoc,LIGOScientific:2017vwq,KAGRA:2021vkt,LIGOScientific:2025slb} and the needs of future
detectors~\cite{LISA:2017pwj,Punturo:2010zz,Ballmer:2022uxx,ET:2025xjr} have turned the relativistic two-body problem into a high-precision frontier of theoretical physics. The task is to solve
Einstein's non-linear field equations to high accuracy using numerical and analytical techniques.
On the analytical side one resorts to perturbation theory, be it
the post-Newtonian (PN) expansion in weak fields and slow motion~\cite{Blanchet:2013haa,Porto:2016pyg,Levi:2018nxp},
the post-Minkowskian (PM) expansion in Newton's constant $G$ at arbitrary velocities~\cite{Kosower:2022yvp,Bjerrum-Bohr:2022blt,Buonanno:2022pgc,DiVecchia:2023frv,Jakobsen:2023oow},
or the gravitational self-force (SF) expansion in the mass ratio~\cite{Mino:1996nk,Poisson:2011nh,Barack:2018yvs,Pound:2019lzj,Gralla:2021qaf}.
Quantum field theory (QFT) methods have considerably advanced
both the PN~\cite{Foffa:2016rgu,Foffa:2019rdf,Foffa:2019yfl,Foffa:2019hrb,Blumlein:2019zku,Foffa:2020nqe,Blumlein:2020pyo,Blumlein:2021txe,Porto:2024cwd,Porto:2026fsd,Blumlein:2021txj,Almeida:2026clf,Brunello:2025gpf,Brunello:2026anu}
and the PM frontiers, the latter in scattering-amplitude~\cite{Neill:2013wsa,Luna:2017dtq,Kosower:2018adc,Cristofoli:2021vyo,Bjerrum-Bohr:2013bxa,Bjerrum-Bohr:2018xdl,Bern:2019nnu,Bern:2019crd,Bjerrum-Bohr:2021wwt,Cheung:2020gyp,Bjerrum-Bohr:2021din,DiVecchia:2020ymx,DiVecchia:2021bdo,DiVecchia:2021ndb,DiVecchia:2022piu,Heissenberg:2022tsn,Damour:2020tta,Herrmann:2021tct,Damgaard:2019lfh,Damgaard:2021ipf,Damgaard:2023vnx,Aoude:2020onz,AccettulliHuber:2020dal,Brandhuber:2021eyq,Bern:2021dqo,Bern:2021yeh,Bern:2022kto,Bern:2023ity,Damgaard:2023ttc,Brandhuber:2023hhy,Brandhuber:2023hhl,DeAngelis:2023lvf,Herderschee:2023fxh,Caron-Huot:2023vxl,FebresCordero:2022jts,Bohnenblust:2023qmy,Bern:2025zno,Bern:2025wyd}
and worldline~\cite{Kalin:2020mvi,Kalin:2020fhe,Kalin:2020lmz,Mogull:2020sak,Jakobsen:2021smu,Dlapa:2021npj,Dlapa:2021vgp,Mougiakakos:2021ckm,Riva:2021vnj,Dlapa:2022lmu,Dlapa:2023hsl,Liu:2021zxr,Mougiakakos:2022sic,Riva:2022fru,Jakobsen:2021lvp,Jakobsen:2021zvh,Jakobsen:2022fcj,Jakobsen:2022zsx,Jakobsen:2022psy,Shi:2021qsb,Bastianelli:2021nbs,Comberiati:2022cpm,Wang:2022ntx,Ben-Shahar:2023djm,Bhattacharyya:2024aeq,Jakobsen:2023ndj,Jakobsen:2023hig,Jakobsen:2023pvx}
based formulations. Here, the worldline quantum field theory (WQFT) formalism~\cite{Mogull:2020sak,Jakobsen:2022psy,Jakobsen:2023oow,Haddad:2024ebn}
has proven highly effective for high-precision scattering computations of the
impulse~\cite{Dlapa:2022lmu,Dlapa:2023hsl,Jakobsen:2023ndj,Jakobsen:2023hig,Jakobsen:2023pvx,Driesse:2024xad,Driesse:2024feo,Driesse:2026qiz},
spin kick~\cite{Jakobsen:2023ndj,Jakobsen:2023hig,Jakobsen:2023pvx},
waveform~\cite{Jakobsen:2021smu,Jakobsen:2021lvp,Bohnenblust:2025gir} and
Magnus operator~\cite{Kim:2024svw,Kim:2025gis,Gonzo:2026yha}.

QFT-based methods are traditionally rooted in a weak-field expansion in powers of $G$, whereas general relativity provides
exact-in-$G$ information such as the Schwarzschild and Kerr black-hole geometries or, for an ultra-boosted black hole
(or massless particle), the
Aichelburg--Sexl (AS) shockwave~\cite{Aichelburg:1970dh}.
Building on such exact backgrounds, the SF
expansion~\cite{Kavanagh:2015lva,vandeMeent:2017bcc,Pound:2021qin,Wardell:2021fyy,Lynch:2023gpu,Kuchler:2024esj,Honet:2025lmk,Kuchler:2025hwx}
and black hole perturbation theory~\cite{Pani:2013pma,Bini:2018qvd,Sasaki:2003xr,Berti:2025hly} give access to the
strong-field regime, where the PM expansion breaks down.
It is thus natural to ask whether the PM series may be resummed diagrammatically.
Indeed, the graviton one-point function of a single massive worldline resums to the Schwarzschild
metric~\cite{Damgaard:2024fqj,Mougiakakos:2024nku,Damgaard:2026kqg}, and
its geodesics follow likewise~\cite{Mougiakakos:2024lif,Hoogeveen:2025tew}. Yet, recent steps towards a QFT-based SF
expansion of the two-body problem~\cite{Cheung:2023lnj,Kosmopoulos:2023bwc,Cheung:2024byb,Bjerrum-Bohr:2025bqg,Kavanagh:2026ivj,Bautista:2026ozj}
still hinge on expanding in $G$.
In \rcite{Bohnenblust:2026ujk} we formulated \emph{black hole response theory} within WQFT, in which the connected graviton
correlators in the presence of a single worldline serve as the effective vertices of a diagrammatic SF expansion.
The one-point response is the background metric, whereas the
two-point response is the graviton propagator on this background, known on shell as the gravitational
Compton amplitude and established for Schwarzschild up to seventh PM
order~\cite{Bjerrum-Bohr:2025bqg,Bjerrum-Bohr:2026fhs,Bautista:2026qse,Ivanov:2026icp,Bautista:2026fcp,Brunello:2026rdk,Brunello:2026lzf,Correia:2026utp}.
The challenge is now to apply these results to the two-body problem.

A particularly clean arena for this is the scattering of a body of mass $m$ off a high-energy massless particle of energy $E$,
whose gravitational field is the Aichelburg--Sexl (AS) shockwave, so that the SF expansion turns into an
expansion in $m/E$. In \rcite{Bohnenblust:2026ujk} we showed that the
one-point response of a massless particle reproduces the exact AS metric, recovered the Dray--'t Hooft
geodesics~\cite{Dray:1984ha,Steinbauer:1997dw} in this background, and computed the two-point response \emph{to all orders} in $G$.
The shockwave has long served as a laboratory for
trans-Planckian scattering~\cite{tHooft:1987vrq,Muzinich:1987in,Verlinde:1991iu,Kabat:1992tb,Amati:1992zb,Amati:1987wq,Amati:1987uf,Camanho:2014apa}
and the radiation emitted in ultra-relativistic
collisions~\cite{Amati:2007ak,Gruzinov:2014moa,Ciafaloni:2015vsa,Ciafaloni:2015xsr,Ciafaloni:2018uwe,Addazi:2019mjh},
and has recently received renewed
attention~\cite{Raj:2023iqn,Raj:2024xsi,Raj:2025hse,Stasto:2026xqw,Blackstad:2026eoa,Alessio:2025isu,Alessio:2026bdi,Buccioni:2026eno,Saavedra:2026ttk,Damgaard:2026zqj,Fursaev:2026mvf}, see in particular~\cite{Rosi:2026zjp} for the 1SF waveform of the massless--massless collision to all orders in $G$.

In this Letter, we employ the results of \rcite{Bohnenblust:2026ujk} to
derive the waveform emitted by a spinless body of mass $m$ crossing a shockwave
of energy $E\gg m$, measured in the rest frame of the body, \emph{exactly} in $G$ and at leading order in $m/E$,
the analogue of the 1SF waveform. It takes the form of a two-dimensional integral over the transverse plane,
which reproduces the Weinberg soft graviton theorem~\cite{Weinberg:1965nx}.
Its PM expansion is governed by a single integral family related to
Lauricella functions, mirroring findings for the massive
scattering waveform in black hole perturbation theory~\cite{Kavanagh:2026ivj}.
The PM series is asymptotic, yet Borel summable. Finally, we compute the total
radiated momentum of the encounter exactly in $G$ and at leading order in $m/E$.

\sec{WQFT Setup}
Our two-body system consists of a probe particle of mass $m$ and a high-energy massless particle of energy $E$ that interact gravitationally, i.e.,
\be\label{eq:action}
S=-\frac{m}{2}\!\int\! \d\tau\, g_{\mu\nu}(x)\dot x^{\mu}\dot x^{\nu}-\frac{E}{2}\!\int\! \d\tau\, g_{\mu\nu}(X)\dot X^{\mu}\dot X^{\nu}+S_{\rm EH}\, ,
\ee
with $S_{\rm EH}$ the Einstein--Hilbert action in de Donder gauge. In WQFT~\cite{Mogull:2020sak,Jakobsen:2022psy} we
expand the metric $g_{\mu\nu}=\eta_{\mu\nu}+\kappa h_{\mu\nu}$ with $\kappa=\sqrt{32\pi G}$
as well as the trajectories around straight lines,
$x^{\mu}=b^{\mu}+v^{\mu}\tau+z^{\mu}(\tau)$ and $X^{\mu}=P^{\mu}\tau/E+Z^{\mu}(\tau)$, and treat $\{ h_{\mu\nu},z^{\mu},Z^{\mu}\}$ as quantum fields, whose tree-level one-point functions solve the classical equations of motion.

The massive (massless) deflections $z^{\mu}$ ($Z^{\mu}$) propagate with $-\I\eta^{\mu\nu}/m(\omega+\iO)^{2}$ (resp.~$m\to E$), and the retarded graviton
propagator~\cite{Jakobsen:2022psy} reads, in a light-cone
prescription~\cite{Mandelstam:1982cb,Leibbrandt:1983pj,Bohnenblust:2026ujk},
\be\label{eq:gravProp}
\begin{tikzpicture}[baseline={(0,-.1)}]
  \drawDirectedGravitonLine{0,0}{1.04,0}
  \drawPerturbativeVertex{0,0}
  \drawPerturbativeVertex{1.04,0}
  \node at (0,0) [left=3pt] {\small $h_\mn(\ell)$};
  \node at (1.04,0) [right=3pt] {\small $h_\rs(\ell)$};
\end{tikzpicture}
\;=\;\frac{\I\mP_{\mu\nu\rho\sigma}}{\ell^{2}+\iO(P\cdot\ell)}\, ,
\ee
with $\mP_{\mu\nu\rho\sigma}=\eta_{\mu(\rho}\eta_{\sigma)\nu}-\frac{1}{D-2}\eta_{\mu\nu}\eta_{\rho\sigma}$ and $P^{2}=0$. The $\iO$ prescription is
equivalent to the standard one~\cite{Bohnenblust:2026ujk}.
\begin{figure}[t]
  \centering
  \includegraphics[width=.85\columnwidth]{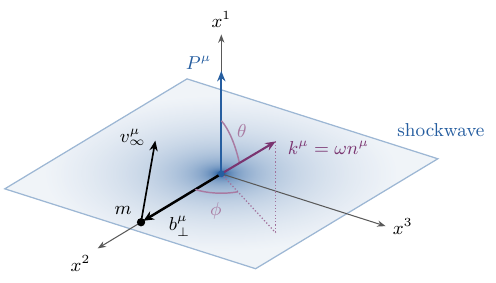}
  \caption{Kinematics: the shockwave with momentum $P^{\mu}$ hits the probe of mass $m$ at impact parameter
  $b_{\perp}^\mu$; the wave is observed in the direction $n^{\mu}$ with angles $\theta$ and $\phi$.
  }
  \label{fig:kinematics}
\end{figure}

In the rest frame of the massive probe,
we take the massless particle to move along the $x^{1}$-axis with null momentum
$P^{\mu}=Ee^{\mu}$, where $e^{\mu}=(1,1,0,0)$. Together with the conjugate null vector
$\bar e^{\mu}=(1,-1,0,0)$ satisfying $e\cdot\bar e=2$, we define light-cone components $k^{-}=e\cdot k$ and
$k^{+}=\bar e\cdot k$ of a general vector $k^{\mu}$,
\be
k^{\mu}=\sfrac{1}{2}(k^{+}e^{\mu}+k^{-}\bar e^{\mu})+k_{\perp}^{\mu}\, ,
\ee
and denote the Euclidean $(D-2)$-dimensional vectors in the transverse plane by $\bperp{k}$.

The worldline vertices couple a graviton to any number of worldline deflections, those of the massless particle (ticked line)
follow from the ones of the massive one (dotted line) by $m\to E$ and $v^\mu\to P^\mu/E$ (modulo the need of an additional
shockwave regulator~\cite{Bohnenblust:2026ujk}).
The pure graviton emission vertex off a massive worldline reads
\be\label{eq:vertex_flat}
\begin{tikzpicture}[baseline={(0,-.1)}]
  \drawDottedLine{-.64,-.35}{.64,-.35}
   \drawDirectedGravitonLine{0,-.35}{0,.53}
  \drawPerturbativeVertex{0,-.35}
  \node at (.6,.1) {\scriptsize $h_{\mu\nu}(k)$};
\end{tikzpicture}
\;=\;-\frac{\I m\kappa}{2}\euler^{\I k\cdot b}v^{\mu}v^{\nu}\dd(v\cdot k)\, ,
\ee
where $\dd(x) = 2\pi \delta(x)$.
The gravitational field of the
isolated massless particle, the graviton one-point function, is exact already at 1PM order~\cite{Bohnenblust:2026ujk} and takes the form
\begin{align}\label{eq:AS_diagram}
\kappa h_{\mu\nu}(x)=
\begin{tikzpicture}[baseline={(0,-.1)}]
  \drawShockwave{0,.35}{-.56,.35}
  \drawShockwave{0,.35}{.56,.35}
  \drawDirectedGravitonLine{0,.35}{0,-.53}
  \drawPerturbativeVertex{0,.35}
  \drawPerturbativeVertex{0,-.53}
\end{tikzpicture}
\; &=\;
\frac{\kappa^{2}}{2}P_{\mu}P_{\nu}
\int_k\, \euler^{\I k\cdot x}\frac{\dd(P\cdot k)}{k^{2}} \nn\\
&= 4Gf(\bperp{x}^{2})\delta(P\cdot x)P_{\mu}P_{\nu}\, ,
\end{align}
where $\int_k=\int\frac{\d^{D}\!k}{(2\pi)^{D}}$.
All higher-order $G$ contributions vanish by virtue of $P^2=0$. This is the Aichelburg--Sexl shockwave~\cite{Aichelburg:1970dh} in $D=4-2\epsilon$  with the transverse profile
\be\label{eq:f_def}
f(\bperp{x}^{2})=-\Gamma(-\epsilon)\bigg(\frac{\bperp{x}^{2}}{4\euler^{\mascheroni}L^{2}}\bigg)^{\epsilon}
=\frac{1}{\epsilon}+\log\frac{\bperp{x}^{2}}{4L^{2}}+\mathcal{O}(\epsilon)\, ,
\ee
$L$ being an arbitrary length scale and the IR epsilon pole
will be absorbed in a retarded time shift later.

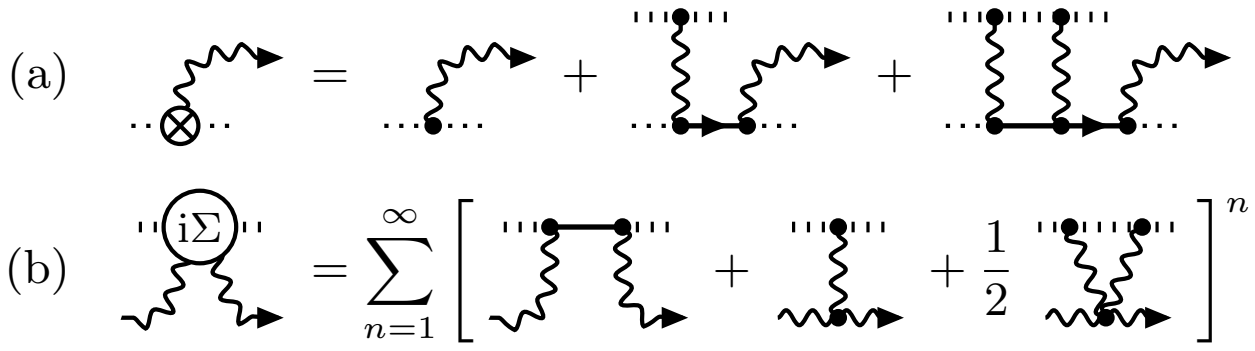
\begin{figure}[t]
\centering
\begin{alignat*}{2}
\text{(a)}\quad&&
\begin{tikzpicture}[baseline={(0,-.1)}]
    \drawDottedLine{0,-.35}{-.36,-.35}
    \drawDottedLine{0,-.35}{.36,-.35}
    \drawCurvedDirectedGravitonLine{0,-.35}{.65,.1}{90}{180}
    \drawSecondaryVertex{0,-.35}
\end{tikzpicture}
&\;=\;
\begin{tikzpicture}[baseline={(0,-.1)}]
    \drawDottedLine{0,-.35}{-.36,-.35}
    \drawDottedLine{0,-.35}{.36,-.35}
    \drawCurvedDirectedGravitonLine{0,-.35}{.65,.1}{90}{180}
    \drawPerturbativeVertex{0,-.35}
\end{tikzpicture}
\;+\;
\begin{tikzpicture}[baseline={(0,-.1)}]
    \drawShockwave{-.44,.37}{-.8,.37}
    \drawShockwave{-.44,.37}{-.08,.37}
    \drawDottedLine{-.44,-.35}{-.8,-.35}
    \drawDottedLine{0,-.35}{.35,-.35}
    \drawGravitonLine{-.44,-.35}{-.44,.37}
    \drawDirectedBHLine{-.44,-.35}{0,-.35}
    \drawCurvedDirectedGravitonLine{0,-.35}{.65,.1}{90}{180}
     \drawPerturbativeVertex{-.44,.37}
    \drawPerturbativeVertex{-.44,-.35}
    \drawPerturbativeVertex{0,-.35}
\end{tikzpicture}
\;+\;
\begin{tikzpicture}[baseline={(0,-.1)}]
    \drawShockwave{-.88,.37}{-1.24,.37}
    \drawShockwave{-.88,.37}{-.44,.37}
    \drawShockwave{-.44,.37}{-.08,.37}
    \drawDottedLine{-.88,-.35}{-1.24,-.35}
    \drawDottedLine{0,-.35}{.35,-.35}
    \drawGravitonLine{-.88,-.35}{-.88,.37}
    \drawGravitonLine{-.44,-.35}{-.44,.37}
    \drawBHLine{-.88,-.35}{-.44,-.35}
    \drawDirectedBHLine{-.44,-.35}{0,-.35}
    \drawCurvedDirectedGravitonLine{0,-.35}{.65,.1}{90}{180}
   \drawPerturbativeVertex{-.88,.37}
    \drawPerturbativeVertex{-.44,.37}
    \drawPerturbativeVertex{-.88,-.35}
    \drawPerturbativeVertex{-.44,-.35}
    \drawPerturbativeVertex{0,-.35}
\end{tikzpicture}
\\[4pt]
\text{(b)}\quad&&
\begin{tikzpicture}[baseline={(0,-.17)}]
    \drawShockwave{0,.2}{-.4,.2}
    \drawShockwave{0,.2}{.4,.2}
    \drawCurvedGravitonLine{0,.2}{-.52,-.4}{-120}{0}
    \drawCurvedDirectedGravitonLine{0,.2}{.52,-.4}{-60}{180}
    \drawSigmaBlob[.24cm]{0,.2}
\end{tikzpicture}
&\;=
\sum_{n=1}^{\infty}\Bigg[
\;\begin{tikzpicture}[baseline={(0,-.17)}]
    \drawShockwave{-.24,.2}{-.6,.2}
    \drawBHLine{-.24,.2}{.24,.2}
    \drawShockwave{.24,.2}{.6,.2}
    \drawCurvedGravitonLine{-.24,.2}{-.64,-.4}{-90}{0}
    \drawCurvedDirectedGravitonLine{.24,.2}{.64,-.4}{-90}{180}
    \drawPerturbativeVertex{-.24,.2}
    \drawPerturbativeVertex{.24,.2}
\end{tikzpicture}\;
+
\;\begin{tikzpicture}[baseline={(0,-.17)}]
    \drawShockwave{0,.2}{-.3,.2}
    \drawShockwave{0,.2}{.3,.2}
    \drawGravitonLine{-.4,-.4}{0,-.4}
    \drawDirectedGravitonLine{0,-.4}{.4,-.4}
    \drawGravitonLine{0,-.4}{0,.2}
    \drawPerturbativeVertex{0,-.4}
    \drawPerturbativeVertex{0,.2}
\end{tikzpicture}\;
+
\frac12
\;\begin{tikzpicture}[baseline={(0,-.17)}]
    \drawShockwave{-.24,.2}{-.5,.2}
    \drawShockwave{-.24,.2}{.24,.2}
    \drawShockwave{.24,.2}{.5,.2}
    \drawGravitonLine{-.4,-.4}{0,-.4}
    \drawDirectedGravitonLine{0,-.4}{.4,-.4}
    \drawGravitonLine{0,-.4}{-.24,.2}
    \drawGravitonLine{0,-.4}{.24,.2}
    \drawPerturbativeVertex{0,-.4}
    \drawPerturbativeVertex{-.24,.2}
    \drawPerturbativeVertex{.24,.2}
\end{tikzpicture}\;
\Bigg]^{n}
\end{alignat*}
\caption{(a) Resummed emission vertex: the flat-space vertex dressed with 2PM-exact geodesic deflections.
(b) The interaction $\Sigma$ takes the form of a geometric series of a 3PM-exact kernel~\cite{Bohnenblust:2026ujk}.}
\label{fig:building_blocks}
\end{figure}

Our probe of mass $m\ll E$, initially at rest with $v^{\mu}=\sfrac{1}{2}(e^{\mu}+\bar e^{\mu})=(1,0,0,0)$, is hit by
the shockwave at proper time $\tau=0$ at the impact parameter $b^{\mu}=b_{\perp}^{\mu}$, which is orthogonal to both
$v^{\mu}$ and $P^{\mu}$, see \Fig{fig:kinematics}. In the probe (or 0SF) limit it follows the Dray--'t Hooft
geodesic~\cite{Dray:1984ha,Steinbauer:1997dw,Bohnenblust:2026ujk}, which we obtain in WQFT from the 2PM-exact one-point function of the
deflection~\cite{Bohnenblust:2026ujk}, given by the last two diagrams in \Fig{fig:building_blocks} (a).
 In the time domain it is a piecewise straight line,
\be\label{eq:DtH}
\bar x^{\mu}(\tau)=(b^{\mu}+v^{\mu}\tau)\theta(-\tau)+(b_\infty^\mu+v_{\infty}^{\mu}\tau)\theta(\tau)\, ,
\ee
with velocity and offset shifts
\begin{align}\label{eq:DtH_data}
  v_{\infty}^{\mu}-v^\mu
  &=
  \Delta\bar v^{\mu}
  =
  -
  \frac{4GE\epsilon f(\bperp{b}^{2})}{|\bperp{b}|^{2}}
  \big(
    b_{\perp}^{\mu}-2G\epsilon f(\bperp{b}^{2})P^{\mu}
  \big)
  \, ,
  \nn\\
  b_\infty^\mu-b^{\mu}
  &=
  \Delta\bar b^{\mu}
  =
  -2Gf(\bperp{b}^{2})P^{\mu}
  \, .
\end{align}
As $\epsilon f(\bperp{b}^2)\to 1$ for $\epsilon\to0$, the probe receives a finite kick towards the centre of the shockwave, whereas
the shift $\Delta\bar b^{\mu}$ along the null direction $P^{\mu}$ is infrared divergent.

The detector observes the emitted radiation at large distance $r$ in the direction
\be\label{eq:n}
n^{\mu}=(1,\cos\theta,\sin\theta\cos\phi,\sin\theta\sin\phi)\, ,
\ee
see \Fig{fig:kinematics}. In light-cone
components, $n^{\pm}=1\pm\cos\theta$
and $\bperp{n}=\sin\theta(\cos\phi,\sin\phi)$, and we exclude the singular forward
direction $\theta=0$ throughout. The polarisation of the emitted gravitational wave $\varepsilon_\pm^\mu\varepsilon_\pm^\nu$ is built from polarisation vectors $\varepsilon_{\pm}^{\mu}$ of helicity $\pm 1$ satisfying
\begin{align}
  \label{eq:gauge-conds}
  \varepsilon_{\pm}^2
  =
  0\, ,
  \quad
  \varepsilon_{+}\cdot \varepsilon_{-} = - 1
  \, ,
  \quad
  \varepsilon_{\pm}\cdot n
  =
  0
  =  \varepsilon_\pm\cdot P
  \, ,
\end{align}
where the last condition fixes the residual gauge freedom.
We have $\varepsilon_{\pm}^{-}=0$ and  $\varepsilon_{\pm}\cdot v=\bperp{n}\!\cdot\vct{\varepsilon}_{\pm,\perp}/n^{-}$ and
suppress the helicity label in the following.
Since $P^\mu$ is lightlike, the helicity polarizations are different from the ones usually encountered for a time-like reference vector in lieu of $P^\mu$.
When contracted with the on-shell gravitons, however, this difference drops out and one can use the conventional helicity vector $\propto \hat\theta^\mu\pm\i\hat\phi^\mu$~\cite{Jakobsen:2021smu}.

\begin{figure*}
\centering
\includegraphics[width=\textwidth]{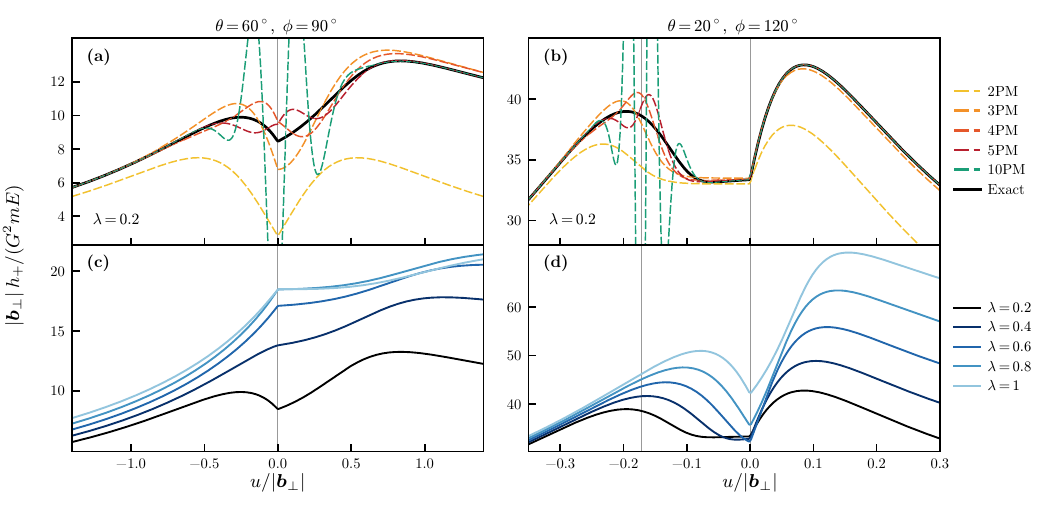}
\caption{
(a+b) Plots of the exact waveform $h^{\rm 1SF}_+(\lambda;u,\theta,\phi)$ and its PM expansions for two generic observation points on the celestial sphere for $\lambda=2GE/|\bperp{b}|=0.2$ and (c+d) for $\lambda$ varying from weak to strong coupling at these points.
The vertical lines mark  $t(0;-\bperp{b})=0$ and $u=0$; they coincide in the left panels, where $\bperp{n}\cdot\bperp{b}=0$. 
These two times correspond to the centre of the shockwave and the position of the probe at the moment of interaction, respectively.
}
\label{fig:waveform}
\end{figure*}

\sec{Gravitational Waveform}
The waveform in the wave zone follows from the WQFT graviton one-point function of the two-body system
as~\cite{Jakobsen:2021smu}
\be\label{eq:waveform_def}
h_{s}(\tilde u,n)=-\frac{\kappa}{4\pi}\int_{\omega}\euler^{-\I\omega \tilde u}
\varepsilon^{\mu}\varepsilon^{\nu}k^{2}\langle h_{\mu\nu}(k)\rangle\Big|_{k^{\mu}=\omega n^{\mu}}\, ,
\ee
where $\int_{\omega}=\int_{-\infty}^{\infty}\frac{\d\omega}{2\pi}$ and the retarded time $\tilde u=n\cdot x=t-r$. The
transverse-traceless (TT) metric perturbation at the observer is $h_{s}/r$.

At leading order in $m/E$ (1SF) the waveform follows from the one-point function
with resummed graphs
\be\label{eq:diagrams}
\langle h_{\mu\nu}(k)\rangle\Big|_{\text{1SF}}
\;=\;
\begin{tikzpicture}[baseline={(0,-.1)}]
    \drawShockwave{-.3,.4}{.3,.4}
    \drawDottedLine{0,-.4}{-.4,-.4}
    \drawDottedLine{0,-.4}{.4,-.4}
    \drawCurvedDirectedGravitonLine{0,-.4}{.65,0}{90}{180}
    \drawSecondaryVertex{0,-.4}
    \node at (.65,.2) {\scriptsize $k$};
\end{tikzpicture}
\;-\;
\begin{tikzpicture}[baseline={(0,-.1)}]
    \drawShockwave{-.3,.4}{.3,.4}
    \drawDottedLine{0,-.4}{-.4,-.4}
    \drawDottedLine{0,-.4}{.4,-.4}
    \drawCurvedDirectedGravitonLine{0,-.4}{.65,0}{90}{180}
    \drawPerturbativeVertex{0,-.4}
    \node at (.65,.2) {\scriptsize $k$};
\end{tikzpicture}
\;+\;
\begin{tikzpicture}[baseline={(0,-.1)}]
    \drawShockwave{0,.4}{-.4,.4}
    \drawShockwave{0,.4}{.4,.4}
    \drawDottedLine{0,-.4}{-.4,-.4}
    \drawDottedLine{0,-.4}{.4,-.4}
    \drawGravitonLine{0,.4}{0,-.4}
    \drawCurvedDirectedGravitonLine{0,.4}{.65,0}{-60}{180}
    \drawSigmaBlob[.24cm]{0,.4}
    \drawSecondaryVertex{0,-.4}
    \node at (-.2,-.05) {\scriptsize $\ell$};
    \node at (.65,.2) {\scriptsize $k$};
\end{tikzpicture}\; ,
\ee
using the resummed vertices of \Fig{fig:building_blocks}~\cite{Bohnenblust:2026ujk}.
Importantly, we subtract the static, $u$-independent
graviton emission from the massive probe. It is part of the Schwarzschild background
due to the probe and not part of the dynamical waveform we are after.

The interaction contribution of \Fig{fig:building_blocks} (b), $\Sigma=\Sigma_{\rm sum}+\Sigma_{\rm rem}$, splits into a resummed part, collecting an infinite series of ladder diagrams, and a remainder that terminates at 2PM order~\cite{Bohnenblust:2026ujk}.
With $q^\mu=k^\mu-\ell^\mu$ the momentum imparted to the outgoing graviton by the shockwave, the resummed part is remarkably compact
\begin{align}\label{eq:Sigma_sum}
  \Sigma_{\rm sum}^{\mu\nu\alpha\beta}(\ell,k)
  \!=\!
  -
  2\I\dd(P\!\cdot\!q)
  (P\!\cdot\!k)
  (\Pi_{\ell}\!\cdot\!\Pi_{k})^{\mu\nu\alpha\beta}
  \mF(\bperp{q})
  \, ,
\end{align}
where $\Pi_{k}$ is the TT projector with reference vector $P^{\mu}$ given in \eqn{eq:projector-def} in the End Matter.
The product $(\Pi_{\ell}\cdot\Pi_{k})^{\mu\nu\alpha\beta}$ is transverse to $P^\mu$ in all indices and to $\ell^\mu$ ($k^\mu$) in the first (last) pair of indices.
The entire $G$-dependence of $\Sigma_{\rm sum}$ resides in the central function
\be\label{eq:F}
  \mF(\bperp{q})
  =
  \!\int\d^{D-2}\bperp{x}\,
  \euler^{-\I\bperp{q}\!\cdot\bperp{x}}
  \big[\euler^{-2\I G(P\cdot k) f(\bperp{x}^{2})}-1\big]
  \, .
\ee
Expanding the exponential reproduces the PM series of ladder diagrams.

The second building block of \eqn{eq:diagrams} is the resummed emission vertex of the probe,
cf.~\Fig{fig:building_blocks} (a).
It follows from evaluating its energy-momentum
tensor on the geodesic of~\eqn{eq:DtH} and reads~\cite{Bohnenblust:2026ujk}
\begin{align}\label{eq:vertex}
\mV^{\mu\nu}(\ell)&=
\begin{tikzpicture}[baseline={(0,-.1)}]
    \drawDottedLine{0,-.35}{-.36,-.35}
    \drawDottedLine{0,-.35}{.36,-.35}
    \drawDirectedGravitonLine{0,-.35}{0,.43}
    \drawSecondaryVertex{0,-.35}
\end{tikzpicture}
=-\I m\kappa\euler^{\I \ell\cdot b}\big(v^{(\mu}\Delta\bar b^{\nu)}+\theta(0)\Delta\bar v^{(\mu}\Delta\bar b^{\nu)}\big)\nn
\\
&-
\frac{m\kappa}{2}\euler^{\I \ell\cdot b}\bigg(\frac{v^{\mu}v^{\nu}}{v\cdot \ell-\iO}
-\frac{\euler^{\I \ell\cdot\Delta\bar b}v_{\infty}^{\mu}v_{\infty}^{\nu}}{v_{\infty}\!\cdot \ell+\iO}\bigg)\, .
\end{align}
The second line is the emission from the incoming and outgoing parts of \eqn{eq:DtH}, the first from the instantaneous shift at the crossing.
For $\Delta\bar v^{\mu}=\Delta\bar b^{\mu}=0$, it reduces to the flat-space vertex of~\eqn{eq:vertex_flat}.

Inserting these building blocks into \eqn{eq:diagrams} and the waveform of \eqn{eq:waveform_def}, we arrive at
\begin{align}\label{eq:h_assembled}
&h_{s}(\tilde u,n)=-\frac{\I\kappa}{4\pi}\int_{\omega}\euler^{-\I\omega \tilde u}\int_{\ell}\varepsilon^{\rho}\varepsilon^{\sigma}\\
&\times\bigg(\dd^{(D)}(\ell-k)\mP_{\mu\nu\rho\sigma}\Big[\mV^{\mu\nu}(\ell)+\frac{\I m\kappa}{2}\euler^{\I\ell\cdot b}\dd(v\cdot\ell)v^{\mu}v^{\nu}\Big]\nn\\
&\hspace{3cm}-\mV^{\mu\nu}(\ell)\frac{\mP_{\mu\nu\alpha\beta}\Sigma^{\alpha\beta\gamma\delta}(\ell,k)\mP_{\gamma\delta\rho\sigma}}
{\ell^{2}+\iO(\ell\cdot P)}\bigg)\, ,\nn
\end{align}
with $k^{\mu}=\omega n^{\mu}$. The computation proceeds in
three steps, detailed in the End Matter. In the last line the conditions of \eqn{eq:gauge-conds} remove the remainder $\Sigma_{\rm rem}$ and the TT property of
$\Sigma_{\rm sum}$ projects out the divergent terms of \eqn{eq:vertex} proportional to
$\Delta\bar b^{\mu}\propto P^{\mu}$. Second, pulling a factor
$\euler^{-2\I GEn^{-}\omega f(\bperp{b}^{2})}$ out of $\mF$ in \eqn{eq:F} trades the retarded time $\tilde u$ for
\be\label{eq:uinf}
u=\tilde u-n\cdot b_\infty=\tilde u-n\cdot b+2GEn^{-}f(\bperp{b}^{2})\, ,
\ee
which differs from $\tilde u-n\cdot b$ by the infrared-divergent Shapiro delay of the outgoing segment of \eqn{eq:DtH}. This absorbs
the epsilon pole and replaces the arbitrary scale $L$ by the physical $|\bperp{b}|/2$.
Third, the remaining integrals over $\omega$ and $\bperp{\ell}$ combine into an elementary three-dimensional Fourier
transform~\cite{Jakobsen:2021smu,Jakobsen:2021lvp}.

Our main result, the four-dimensional waveform of a probe crossing the shockwave, exact in $G$ at leading order in $m/E$, reads
\begin{align}
  \label{eq:result}
  &h_{s}^\text{1SF}(\lambda;u,n)
  =
  Gm
  \big[
  \Delta h_s
  \theta(u)
  +
  \mathcal{I}_s(\lambda;u,n)
  \big]
  \, ,
  \\[.3cm]
  &\mathcal{I}_s(\lambda;u,n)
  =
  -
  \frac{2}{\pi n^{-}}
  \!\int\!\d^{2}\bperp{r}\,
  \frac{(\bperp{\varepsilon}\!\cdot\bperp{r})^{2}}{|\bperp{r}|^{4}}
  \notag\\
  &\hspace{.6cm}\times\Bigg[
    g\bigg(
      \frac{t(\lambda;\bperp{r})}{
        \sqrt{t^2(\lambda;\bperp{r})+\bperp{r}^2}
      }
    \bigg)
    -
    g\bigg(
      \frac{t(0;\bperp{r})}{
        \sqrt{t^2(0;\bperp{r})+\bperp{r}^2}
      }
    \bigg)
  \Bigg]
  \, ,
  \notag
\end{align}
with $g(\xi)=3\xi-\xi^{3}$, the weak field PM parameter $\lambda = 2GE/|\bperp{b}|$ and
\begin{align}
\label{eq:t_def}
  t(\lambda;\bperp{r})
  &=
   \frac{
    u
    +
    \bperp{n}\!\cdot\bperp{r}
  }{n^-}
 +
 \lambda|\bperp{b}|
  \log\frac{(\bperp{r}\!+\bperp{b})^2}{\bperp{b}^2}
  \, ,
\end{align}
as well as the memory term
\begin{align}\label{eq:deltah}
  G m \Delta h_s(\lambda;n)
  =
  -
  4Gm\bigg[
    \frac{(\varepsilon\cdot v_\infty)^2}{n\cdot v_\infty}
    -
    \frac{(\varepsilon\cdot v)^2}{n\cdot v}
  \bigg]
  \, ,
\end{align}
in accordance with the Weinberg soft theorem~\cite{Weinberg:1965nx} or Braginsky--Thorne formula~\cite{Braginsky:1987kwo}.
Note that $t(\lambda;\bperp{r})$ is the Shapiro-delayed retarded time relative to a crossing of the shockwave at $\bperp{b}\!+\bperp{r}$ instead of $\bperp{b}$.
All regulator dependence has been absorbed in the retarded time $u$.
At the crossing of the shockwave, $u=0$, the integral of \eqn{eq:result} tends to $-\sfrac12Gm\Delta h_{s}\operatorname{sgn}u$ up to a constant, so that the waveform is continuous at $u=0$,
whereas it falls off as $\mathcal{O}(|u|^{-1})$ at early and late times, leaving $Gm\Delta h_{s}$ as the full memory, see the Supplemental Material.

We may recover the perturbative expansion  upon Taylor expanding
the $g$-functions of \eqn{eq:result} in the PM-expansion parameter $\lambda$
and swapping integration with summation (the PM expansion of the memory term is trivial).
The PM integrands may be transformed into an effective 1-loop form upon absorbing powers of
logarithms into a fractional power, introducing a Feynman parameter expresses the problem in terms of
Lauricella hypergeometric functions.
See the Supplemental Material, where we provide analytic results up to 4PM order.
Importantly, the $n$PM order result evaluates to multiple polylogarithms (MPLs) up
to weight $(n-2)$. Alternatively, a numerical evaluation of the 1D integral is easily
accessible at any PM order.
In \Fig{fig:waveform} we plot the exact waveform \eqn{eq:result} for the two observation directions together with the PM perturbative results up to 10PM. One clearly sees
a worsening at higher PM orders signalling an asymptotic expansion.

\begin{figure}[t]
\centering
\newcommand{\drawFittedGraviton}[1]{
  \path [decorate, decoration={markings, mark=at position 0 with {\xdef\gravitonLength{\pgfdecoratedpathlength}}}] #1 ;
  \pgfmathsetmacro{\gravitonSegment}{\gravitonLength/(max(1,round(\gravitonLength/5))+.02)}
  \draw [photonTest, decoration={segment length=\gravitonSegment pt}] #1 ;}
\begin{tikzpicture}[x=2.8pt,y=2.8pt,x radius=27.5,y radius=9.5]
    \drawShockwave{5,15}{45,15}
    \drawDottedLine{-3,0}{12,0}
    \foreach \v/\ang in {v0/180,v1/144.9,v2/123.06,v3/105.83,v4/90}
      {\coordinate (\v) at ($(31.5,0)+(\ang:27.5 and 9.5)$);}
    \coordinate (vn) at (39.7,9.5);
    \drawFittedGraviton{(v0) arc [start angle=180, end angle=144.9]}
    \drawFittedGraviton{(v1) arc [start angle=144.9, end angle=123.06]}
    \drawFittedGraviton{(v2) arc [start angle=123.06, end angle=105.83]}
    \drawFittedGraviton{(v3) arc [start angle=105.83, end angle=90]}
    \drawGravitonLine{33.7,9.5}{v4}
    \drawGravitonLine{37.5,9.5}{vn}
    \foreach \x in {-1.1,0,1.1}
      {\fill (35.6+\x,9.5) circle (.36pt);}
    \drawDirectedGravitonLine{vn}{48.7,9.5}
    \foreach \v in {v1,v2,v3,v4,vn}
      {\drawFittedGraviton{(\v |- 0,15) -- (\v)}
       \drawPerturbativeVertex{\v |- 0,15}
       \drawPerturbativeVertex{\v}}
    \begin{scope}[x=1cm,y=1cm]\drawPerturbativeVertex{v0}\end{scope}
    \foreach \v/\lab in {v1/1,v2/2,v3/3,v4/4,vn/n}
      {\node at (\v |- 0,15) [above=1.5pt] {\scriptsize $\lab$};}
    \node at (46.2,12.2) {\scriptsize $k$};
\end{tikzpicture}
\caption{Ladder diagrams constituting the asymptotic PM expansion of the 1SF waveform
$h_{s}(u, n)$ of \eqn{eq:borelsum}. The top (bottom) line is massless (massive).}
\label{fig:ladder}
\end{figure}
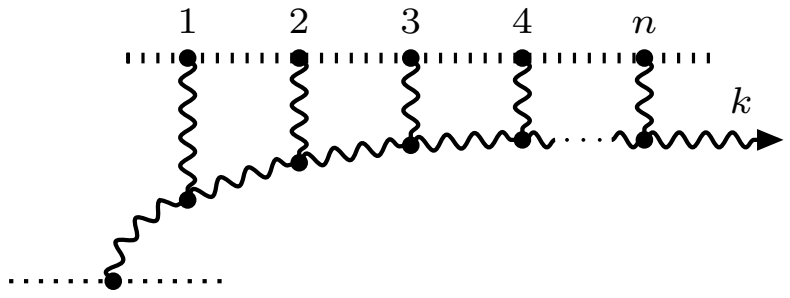

\begin{figure}[t]
  \centering
  \includegraphics[width=\columnwidth]{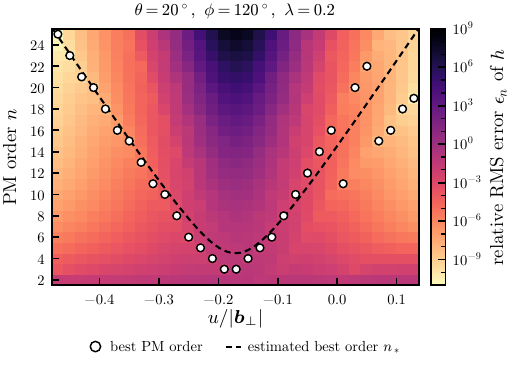}
  \caption{Accuracy of the PM expansion of the waveform at the \Fig{fig:waveform} (b)
  point.
 Colour encodes the relative root-mean-square error
  $\epsilon_n=\big(|h_n-h|^2/|h|^2\big)^{1/2}$ of the $n$PM waveform $h_n$ to
  the exact result $h=h_++\I h_\times$ of \eqn{eq:result}. Circles mark the most accurate PM order at a given time and the dashed line shows the estimated optimal
  truncation $n_{\ast}$ predicted by the Borel analysis.
  The circles scatter about $n_{\ast}$ as the oscillating $h_n$ repeatedly cross $h$, causing accidental dips in $\epsilon_n$ that wider bins in $u$ would average out at the cost of resolution.}
  \label{fig:err_map}
\end{figure}

\sec{Borel summability}
The non-trivial $G$-dependence of our 1SF waveform resides in the
logarithmic term of \eqn{eq:t_def}. The dominant contribution to the 2D integral stems
from the centre of the shockwave $\bperp{r}=-\bperp{b}$. Introducing polar coordinates, with $| \bperp{r}+ \bperp{b}|=|\bperp{b}|\euler^{-\frac{w}{2}}$,
isolates this dominant region and transforms the waveform into a Borel--Laplace integral
\be
h_{s}(\hatt, n)
\simeq-\frac{2Gm}{n^{-}}\frac{(\bperp{\varepsilon}\!\cdot\bperp{b})^{2}}{\bperp{b}^{2}}
\int_{0}^{\infty}\d w\, \euler^{-w}
\bar g(\hatt-\lambda w) \, ,
\ee
with $\bar g(x) = g(x/\sqrt{1+x^{2}})$ and
$\hatt=t(0;-\bperp{b})/|\bperp{b}|$.  Performing the PM expansion of $\bar g$ and swapping the sum
with the integral yields the PM expansion with coefficients of factorial growth
\be\label{eq:borelsum}
h_{s}(\hatt, n) \sim  Gm \sum_{n\geq 1} \Gamma(n+\sfrac{3}{2})\frac{\lambda^{n}}{(1+\hatt^{2})^{\frac{n}{2}}}\, ,
\ee
 i.e., the PM series is asymptotic. In fact, it is solely given by the ladder diagrams of \Fig{fig:ladder}.
Importantly, it is optimally truncated at $n_{\ast}$PM order with $n_{\ast}= (1+\hatt^{2})^{\frac12}/\lambda-\sfrac{1}{2}$, as we show in the Supplemental
Material. The breakdown of the PM expansion is therefore first seen at $\hatt=0$, i.e., $n_{\ast}=\lambda^{-1}-1/2$. This is indeed numerically observed in \Fig{fig:waveform} (a+b)
for $\lambda=0.2$, with the best approximation at 4PM or 5PM order.
The full time dependence of the optimal truncation is displayed in \Fig{fig:err_map} for the observation direction of \Fig{fig:waveform} (b): at all retarded times the best PM
order closely follows $n_{\ast}$, which is smallest around $\hatt=0$ and grows linearly with $|\hatt|$ at early and
late times, where the PM expansion remains reliable to high orders.

\sec{Radiated four-momentum} Equipped with the exact 1SF waveform of \eqn{eq:result}, we may now establish the total radiated four-momentum via \cite{Damour:2020tta}
\be\label{eq:flux}
P^\mu_\text{rad}= \frac{1}{16\pi G} \int\d u\,\d\Omega\, |\partial_{u} h^\text{1SF}_s(u,n)|^2n^\mu\, .
\ee
Following a derivation which we relegate to the End Matter, we arrive at
\begin{subequations}
\label{eq:radiated-mom}
\begin{align}
  \label{eq:Pminus}
  P_{\rm rad}^{-}
  &=
  \int_{0}^\infty\d k^-\,
  \frac{\d P_{\rm rad}^-}{\d k^-}
  \\
  &\hspace{-1cm}=
  \frac{
    4Gm^2
  }{
    \pi^{2}
  }
  \int_0^\infty\d k^-\,
  (k^-)^2
  \int\d^{2}\bperp{r}\,
  \big[
    K_{2}(|k^-\bperp{r}|)
  \sin
  (k^-\Phi)
  \big]^2
  \, ,
  \notag\\[.4cm]
  \label{eq:Pperp}
  P_{\rm rad,\perp}^\mu
  &=
  -
  \frac{
    8G^2 E m^{2}
  }{
    \pi^{2}
  }
  \int_{0}^\infty\d k^-\,
  (k^-)^{2}
  \\
  &\hspace{-.6cm}\times
  \int\d^{2}\bperp{r}\,
  \bigg[
    \frac{
      r_\perp^\mu+b_\perp^\mu
    }{
      (\bperp{r}\!+\bperp{b})^{2}
    }
    +
    \frac{
      b_\perp^\mu
    }{
      \bperp{b}^{2}
    }
  \bigg]
  \big[
    K_{2}(|k^-\bperp{r}|)
  \sin
  (k^-\Phi)
  \big]^2
  \, ,
  \notag
\end{align}
\end{subequations}
where
\begin{align}
  \label{eq:split}
  \Phi(\bperp{r})
  =
  G E
  \bigg[
      \log\frac{(\bperp{r}\!+\bperp{b})^2}{\bperp{b}^2}
      -
      \frac{
          2\bperp{r}\!\cdot\bperp{b}
      }{
          \bperp{b}^2
      }
  \bigg]
  \, .
\end{align}

\noindent
These expressions agree with an appropriate limit of ref.~\cite{Saavedra:2026ttk}.
Indeed, we also find that $P_{\rm rad}^+$ diverges, as one would expect of the component collinear with the shockwave.
Expanding \eqn{eq:Pminus} (\eqn{eq:Pperp}) to the leading 3PM (4PM) order, we also find agreement with (the appropriate limit of) ref.~\cite{Herrmann:2021lqe} (ref.~\cite{Dlapa:2022lmu}).
Additionally, we find that the differential spectrum $\d P_{\rm rad}^-/\d k^-$ reduces exactly to the one of ref.~\cite{Gruzinov:2014moa}.
To see that, we take the probe to be massless, $m/E\to0$, but keep fixed the massless--massless PM parameter $G^2mE/|\bperp{b}|^2$, which is proportional to the square of the leading-order massless--massless scattering angle.
In taking the limit, we must also identify $k^-/m$ with the ratio of the graviton frequency to half of the centre-of-mass energy.
See the End Matter for more details.

\sec{Conclusions}
In this Letter, we have employed resummed WQFT to determine the gravitational waveform emitted in the scattering of
a compact body of mass $m$ off a high-energy massless particle exactly in $G$ and at leading order in $m/E$, arriving
at the compact two-dimensional integral of \eqn{eq:result}, demonstrating the
asymptotic nature of the two-body PM expansion.
The natural next step, which we leave for future work, is to compute the
momentum kick (or impulse) of the massive body in this encounter
from the same response functions and resummed vertices~\cite{Bohnenblust:2026ujk}.
The long-term goal is to carry this programme over to the scattering of two massive bodies and to compute 1SF
observables exactly in $G$.

\sec{Acknowledgments}
We thank Stefano De Angelis, Raj Patil, Johannes Pirsch, Emanuele Rosi, Kathrin Stoldt and Gabriele Veneziano for discussions and
important comments.
This work was funded by the Deutsche Forschungsgemeinschaft
(DFG, German Research Foundation)
Projektnummer 417533893/GRK2575 ``Rethinking Quantum Field Theory'' (LB,CJE)
and  by the European Union through the
European Research Council under grant ERC Advanced Grant 101097219 (GraWFTy) (JH,GUJ,JP).
Views and opinions expressed are however those of the authors only and do not necessarily reflect those of the European Union or European Research Council Executive Agency. Neither the European Union nor the granting authority can be held responsible for them.
We acknowledge the use of agentic LLMs (Anthropic Claude Opus and Fable) for assisting in coding, computing, checking and numerically evaluating
our results as well as producing figures and plots.

\makeatletter
\def\bibsection{\par\begingroup\baselineskip26\p@\bib@device{\hsize}{72\p@}\endgroup\nobreak\@nobreaktrue\addvspace{19\p@}}
\makeatother
\bibliographystyle{JHEP}
\bibliography{waveform,shockwaveform}

\section*{End Matter}

\sec{Derivation of the waveform}
Here we spell out the steps leading to the waveform of \eqn{eq:result}. The TT projector entering $\Sigma_{\rm sum}$ of \eqn{eq:Sigma_sum} reads
\begin{subequations}
  \label{eq:projector-def}
\begin{align}
  \Pi_{k}^{\mu\nu\alpha\beta}
  &=
  \pi_{k}^{\mu(\alpha}\pi_{k}^{\beta)\nu}
  -
  \tfrac{1}{D-2}\pi_{k}^{\mu\nu}\pi_{k}^{\alpha\beta}
  \, ,
  \\
  \pi_{k}^{\mu\nu}
  &=
  \eta^{\mu\nu}
  +
  \frac{
    k^{2}P^{\mu}P^{\nu}
    -
    2(P\cdot k)k^{(\mu}P^{\nu)}
  }{(P\cdot k)^{2}}
  \, .
\end{align}
\end{subequations}
Assembling the diagrams of \eqn{eq:diagrams} in the 1SF waveform of~\eqn{eq:waveform_def}, we arrive at~\eqn{eq:h_assembled}.
The second line of this expression derives from the first two diagrams of \eqn{eq:diagrams}, which we
denote by $h_s^{\rm free}(\tilde u,n)$. Here, the subtraction of the static emission simply flips the pole prescription of the first term in \eqn{eq:vertex} to $v\cdot k+\iO$. Then, using the Fourier definition of the Heaviside theta function, along with $n\cdot v$ and $n\cdot v_\infty$ both being positive, we find
\begin{align}\label{eq:h_free}
  h_{s}^{\rm free}(u,n)
  &=
  -
  4Gm
  \frac{(\varepsilon\cdot v_{\infty})^{2}}{n\cdot v_{\infty}}
  \theta(u)
  \notag\\
  &\hspace{1cm}+
  4Gm
  \frac{(\varepsilon\cdot v)^{2}}{n\cdot v}
  \theta( u+n\cdot \Delta \bar{b})
  \, ,
\end{align}
with the retarded time $u$ of \eqn{eq:uinf}, defined relative to where the outgoing segment meets the shockwave.

Moving on to the interaction term in~\eqn{eq:h_assembled}, simplifications occur.
First, $\mP\cdot\Sigma_{\rm sum}\cdot\mP=\Sigma_{\rm sum}$ due to the TT property of $\Sigma_{\rm sum}$.
Second, due to the conditions in \eqn{eq:gauge-conds}, each of the tensor structures in the remainder~\cite{Bohnenblust:2026ujk} is annihilated by $\varepsilon_\alpha\varepsilon_\beta$, so $\Sigma_{\rm rem}^{\mu\nu\alpha\beta}\varepsilon_{\alpha}\varepsilon_{\beta}=0$.
Third, due to \eqn{eq:gauge-conds} and the TT property of $\Sigma_{\rm sum}$, the (divergent) terms of \eqn{eq:vertex} proportional to $\Delta\bar b^{\mu}\propto P^{\mu}$ drop out.
We then resolve the delta function of $\Sigma_{\rm sum}$ in~\eqn{eq:Sigma_sum}, which sets $\ell^{-}=n^{-}\omega$, and perform the $\ell^{+}$ integration by residues.
The outgoing segment of $\mV^{\mu\nu}(\ell)$ in~\eqn{eq:vertex} does not contribute, as both poles of the integrand lie in the same half-plane.
The pole of the incoming segment sets $v\cdot\ell=0$, i.e., $\ell^{+}=-n^{-}\omega$, where the remaining tensor structure evaluates to
\begin{align}\label{eq:pol_identity}
  (\Pi_{\ell}\cdot\Pi_{k})^{\alpha\beta\rho\sigma}v_{\alpha}v_{\beta}\varepsilon_{\rho}\varepsilon_{\sigma}
  =
  \frac{(\bperp{\ell}\!\cdot\bperp{\varepsilon})^{2}}{(n^{-}\omega)^{2}}
 \, .
\end{align}
Splitting $h_{s}=  h_{s}^{\rm free}+ h_{s}^{\Sigma}$ one obtains
\begin{align}
  \label{eq:h_Sigma}
  h_{s}^{\Sigma}(\tilde u,n)
  &=
  \frac{\I m\kappa^{2}}{4\pi}\int_{\omega,\bperp{\ell}}
  \euler^{-\I(\omega \tilde u+\bperp{\ell}\!\cdot\bperp{b})}\mF(\omega\bperp{n}\!-\bperp{\ell})\nn\\
  &\hspace{1.5cm}\times\frac{(\bperp{\ell}\!\cdot\bperp{\varepsilon})^{2}}{(n^{-}\omega+\iO)\big((n^{-}\omega)^{2}+\bperp{\ell}^{2}\big)}
  \, .
\end{align}
We proceed by rewriting $\mF$ from \eqn{eq:F} by pulling out an overall exponential factor of $f(\bperp{b}^{2})$ resulting in the following split,
\begin{widetext}
\begin{align}
  \label{eq:split-F}
  \mF(\bperp{q})
  =
  \euler^{-2\I GEn^-\omega f(\bperp{b}^{2})}
  \!\int\!\d^{D-2}\bperp{x}\,
  \euler^{-\I\bperp{q}\!\cdot\bperp{x}}
  \big[
    \euler^{-2\I GEn^-\omega[f(\bperp{x}^{2})-f(\bperp{b}^{2})]}
    -
    1
  \big]
  +
  \dd^{(D-2)}(\bperp{q})
  \big[
    \euler^{-2\I GEn^-\omega f(\bperp{b}^{2})}
    -
    1
  \big]
  \, ,
\end{align}
\end{widetext}
This trick allows $\tilde u$ to absorb the IR divergence and concomitantly replaces the arbitrary
scale $L$ by the physical $|\bperp{b}|/2$ in the waveform.
Inserting the second term of \eqn{eq:split-F} into \eqn{eq:h_Sigma} and using $2n^{-}(n\cdot v)=(n^{-})^{2}+\bperp{n}^{2}$, we obtain
\begin{align}
  h_s^{\Sigma,\dd}
  =
  -
  4Gm\frac{(\varepsilon\cdot v)^2}{n\cdot v}
  \Big[
    \theta(u+n\cdot \Delta\bar{b})-\theta(u)
  \Big]
  \, ,
\end{align}
which combined with the free part of~\eqn{eq:h_free} yields
\begin{align}
  h_{s}^{\rm free}
  +
  h_{s}^{\Sigma,\dd}
  =
  Gm
  \Delta h_s
  \theta(u)
  \, ,
\end{align}
with $\Delta h_{s}$ of \eqn{eq:deltah}.

Next, the phases of the first term of \eqn{eq:split-F} and of \eqn{eq:h_Sigma} combine into
\begin{align}
  \euler^{\I\bperp{\ell}\!\cdot\bperp{r}}
  \big[
    \euler^{-\I n^{-}\omega t(\lambda;\bperp{r})}
    -
    \euler^{-\I n^-\omega t(0;\bperp{r})}
  \big]
  \, ,
\end{align}
where $\bperp{r}=\bperp{x}\!-\bperp{b}$ and
\begin{align}
  \label{eq:t_D}
  t(\lambda;\bperp{r})
  =
 \frac{ u
  +
  \bperp{n}\!\cdot\bperp{r}}{n^{-}}
  +
  \lambda|\bperp{b}| \Big[f(\bperp{x}^2)-f(\bperp{b}^2)\Big]
  \, ,
\end{align}
is the $D$-dimensional Shapiro-delayed time relative to a crossing of the shockwave at $\bperp{x}$ instead of $\bperp{b}$.
As one has
\begin{align}
  f(\bperp{x}^2)-f(\bperp{b}^2)
  =
  \log\frac{(\bperp{r}\!+\bperp{b})^2}{\bperp{b}^2}
  +
  \mO(\eps)
  \, ,
\end{align}
the infrared pole and the scale $L$ have been absorbed in $u$, rendering the phase finite.
Therefore, we work in four dimensions in the following, where \eqn{eq:t_D} coincides with \eqn{eq:t_def}.

Introducing the three-vector $\vct\ell=(\ell^0,\bperp{\ell})$ with $\ell^0=n^{-}\omega$ and conjugate variable $\tau$, we are left with the task of computing the three-dimensional Fourier transform~\cite{Jakobsen:2021smu,Jakobsen:2021lvp}
\begin{align}
  \label{eq:FT3}
  &\int\frac{\d^{3}\vct\ell}{(2\pi)^{3}}\,
  \frac{
    \euler^{\I(-\ell^0\tau+\bperp{\ell}\!\cdot\bperp{r})}
    (\bperp{\ell}\!\cdot\bperp{\varepsilon})^{2}
  }{(\ell^0+\iO)\vct\ell^{2}}
  \\
  &\hspace{2.5cm}=
  \frac{\I(\bperp{\varepsilon}\!\cdot\bperp{r})^{2}}{4\pi|\bperp{r}|^{4}}
  \Bigg[
    2
    +
    g\bigg(
      \frac\tau{
        \sqrt{\tau^2+\bperp{r}^2}
      }
    \bigg)
  \Bigg]
  \, ,
  \notag
\end{align}
where $g(\xi)=3\xi-\xi^3$ using $\bperp{\varepsilon}^{2}=0$.
The two terms in the integral of \eqn{eq:split-F} then call for an application of the above formula setting $\tau$ to $t(\lambda;\bperp{r})$ and $t(0;\bperp{r})$ as provided in \eqn{eq:t_def}. Collecting all terms, we arrive at \eqn{eq:result}.

\sec{Derivation of the radiated momentum}
To derive the radiated momentum, we must first find an expedient form of the derivative of the waveform.
To that end, we use that the derivative of the memory term in~\eqn{eq:result} may be expressed as
\begin{align}
  \label{eq:memory-J}
  Gm
  \Delta h_s
  \delta(u)
  =
  \frac{
    2Gm
  }{
    \pi n^-
  }
  \partial_{u}
  \big[
    J(\bperp{n}')
    -
    J(\bperp{n})
  \big]
  \, ,
\end{align}
where
\begin{align}
  \label{eq:J-def}
  &J(\bperp{m})
  =
  \int\d^2\bperp{r}\,
  \frac{
    (\bperp{\varepsilon}\!\cdot\bperp{r})^2
  }{|\bperp{r}|^4}
  g\bigg(
    \frac{s(\bperp{r},\bperp{m})}{\sqrt{
      s^2(\bperp{r},\bperp{m})
      +
      \bperp{r}^2
    }}
  \bigg)
  \, ,
  \notag\\
  &s(\bperp{r},\bperp{m})
  =
  \frac{
    u
    +
    \bperp{m}\!\cdot\bperp{r}
  }{n^-}
  \, ,
\end{align}
and
\begin{align}
  \label{eq:nprime}
  \bperp{n}'
  =
  \bperp{n}
  +
  4GEn^-
  \frac{
    \bperp{b}
  }{
    \bperp{b}^2
  }
  \, ,
\end{align}
which plays the role of $\bperp{n}$ for the outgoing velocity:
\begin{align}
  \label{eq:v-relations}
  \varepsilon\cdot v_\infty
  &=
  \frac{
    \bperp{\varepsilon}\!\cdot\bperp{n}'
  }{
    n^-
  }
  \, ,
  \quad\;\;
  2n^-(n\cdot v_\infty)
  =
  (n^-)^2
  +
  \bperp{n}'^2
  \, .
\end{align}
Then, to see that \eqn{eq:memory-J} holds, we use
\begin{align}
  \label{eq:what-is-J-der}
  \partial_{u}
  J(\bperp{m})
  =
  -4\pi\frac{
    (\bperp{\varepsilon}\!\cdot\bperp{m})^2
  }{
    (n^-)^2
    +
    \bperp{m}^2
  }\delta(u)
  \, ,
\end{align}
which is proven in the Supplemental Material.

As both times of \eqn{eq:result} can be expressed as
\begin{align}
  \label{eq:t-shift}
  t(0;\bperp{r})
  &=
  s(\bperp{r},\bperp{n})
  \, ,
  \\
  t(\lambda;\bperp{r})
  &=
  s(\bperp{r},\bperp{n}')
  +
  2\Phi(\bperp{r})
  \, ,
\end{align}
with $\Phi(\bperp{r})$ defined in \eqn{eq:split}, we may, by adding and subtracting the term with $s(\bperp{r},\bperp{n}')$, split the integral of \eqn{eq:result} as
\begin{align}
  \label{eq:I-split}
  \mathcal{I}_s
  &=
  \frac2{
    \pi n^-
  }
  \big[
    J(\bperp{n})
    -
    J(\bperp{n}')
  \big]
  -
  \frac2{
    \pi n^-
  }
  \int\d^2\bperp{r}\,
  \frac{
    (\bperp{\varepsilon}\!\cdot\bperp{r})^2
  }{
    |\bperp{r}|^4
  }
  \notag\\
  &\hspace{-.45cm}\times\!\!
  \Bigg[
    g\bigg(\mkern-2mu
      \frac{t(\lambda;\bperp{r})}{\sqrt{t^2(\lambda;\bperp{r})\!
      +\!
      \bperp{r}^2}}
    \mkern-2mu\bigg)\!\mkern-2mu
    -\!\mkern-2mu
    g\bigg(\mkern-2mu
      \frac{s(\bperp{r},\bperp{n}')}{\sqrt{s^2(\bperp{r},\bperp{n}')
      \!
      +\!
      \bperp{r}^2}}
    \mkern-2mu\bigg)
  \Bigg]
  \, .
\end{align}
Then, by \eqn{eq:memory-J}, the derivative of the first term cancels the one of the memory, such that
\begin{align}
  \label{eq:hdot}
  \partial_{u}h_s(u,n)
  &=
  -
  \frac{
    2Gm
  }{
    \pi n^-
  }
  \int\d^2\bperp{r}\,
  \frac{
    (\bperp{\varepsilon}\!\cdot\bperp{r})^2
  }{
    |\bperp{r}|^4
  }
  \\
  &\hspace{-1.6cm}\times
  \partial_{u}
  \Bigg[
    g\bigg(
      \frac{t(\lambda;\bperp{r})}{\sqrt{t^2(\lambda;\bperp{r})+\bperp{r}^2}}
    \bigg)
    -
    g\bigg(
      \frac{s(\bperp{r},\bperp{n}')}{\sqrt{s^2(\bperp{r},\bperp{n}')+\bperp{r}^2}}
    \bigg)
  \Bigg]
  \, .
  \notag
\end{align}
Next, we want to compute the Fourier transform of this quantity.
As the derivative of $g$ is very simple,
\begin{align}
  \label{eq:g-der}
  \partial_\tau
  g\bigg(
    \frac{\tau}{\sqrt{\tau^2+\bperp{r}^2}}
  \bigg)
  =
  \frac{
    3|\bperp{r}|^4
  }{
    (\tau^2+\bperp{r}^2)^\frac52
  }
  \, ,
\end{align}
we can use the elementary Fourier transform
\begin{align}
  \label{eq:FT1}
  \int\d\tau\,
  \frac{
    \euler^{\I\omega\tau}
  }{
    (\tau^2+\bperp{r}^2)^{\frac52}
  }
  &=
  \frac{
    2\omega^2
  }{
    3\bperp{r}^2
  }
  K_2(|\omega\bperp{r}|)
  \, ,
\end{align}
with $K_2$ being the modified Bessel function of the second kind.
As both terms in \eqn{eq:hdot} share the same dependence on $u$ and $\bperp{n}'$, differing only by the presence of $\Phi$ in the first term, we obtain
\begin{align}
  \label{eq:htilde}
  &h_s(\omega,\bperp{k}')
  =
  \frac\I\omega
  \int\d u\,
  \euler^{\I\omega u}
  \partial_{u}h_s
  =
  -
  \frac{
    4\I Gm
  }{
    \pi
  }
  k^-
  \int\d^2\bperp{r}
  \notag\\
  &\times\frac{
    (\bperp{\varepsilon}\!\cdot\bperp{r})^2
  }{
    \bperp{r}^2
  }
  K_2(|k^-\bperp{r}|)\,
  \euler^{-\I\bperp{k}'\!\cdot\bperp{r}}
  \Big[
    \euler^{-2\I k^-\Phi}
    -
    1
  \Big]
  \, ,
\end{align}
where $k^-=n^-\omega$ and $\bperp{k}'=\omega\bperp{n}'$.

To obtain \eqn{eq:radiated-mom}, we insert two copies of \eqn{eq:htilde} into \eqn{eq:flux}, where the integral over $u$ then sets the two frequencies equal.
We then change variables as
\begin{align}
  n^-\omega^2\d\omega\,\d\Omega
  =
  \d k^-\,\d^2\bperp{k}'
  \, ,
\end{align}
after which the transverse momentum integral produces a delta function in position, killing one of the position integrals.
Finally, using
\begin{align}
  \big|\euler^{-2\I k^-\Phi}-1\big|^2
  =
  4\sin^2(k^-\Phi)
  \, ,
\end{align}
we obtain \eqn{eq:radiated-mom}.
The plus component, and with it the rest-frame energy, diverges.
Physically, this is due to radiation collinear with the shockwave.

Let us now describe how the Gruzinov--Veneziano formula~\cite{Gruzinov:2014moa} follows from \eqn{eq:Pminus}.
As described in the main text, we take $m/E\to0$ while keeping $G^2mE/\bperp{b}^2$ fixed and setting
\begin{align}
  k^-
  =
  \frac{m\omega_{\rm GV}}{E_{\rm GV}}
  \, ,
\end{align}
where $E_{\rm GV}=\sqrt{mE/2}$ is half of the centre-of-mass energy.
In this limit, the argument of the sine, which goes as $m\Phi(\bperp{r})/E_{\rm GV}$, is unchanged.
The Bessel function, however, is expanded for small arguments,
\begin{align}
  K_2\bigg(
    \frac{
      m\omega_{\rm GV}|\bperp{r}|
    }{
      E_{\rm GV}
    }
  \bigg)
  =
  \frac{
    2E_{\rm GV}^2
  }{
    m^2\omega_{\rm GV}^2\bperp{r}^2
  }
  +
  \mO\big((m/E_{\rm GV})^0\big)
  \, .
\end{align}
This leads to
\begin{align}
  \frac{\d P_{\rm rad}^-}{\d k^-}
  \to
  \frac{\d E_{\rm GW}}{\d\omega_{\rm GV}}
  =
  \frac{
    16GE_{\rm GV}^2
  }{
    \pi^2\omega_{\rm GV}^2
  }
  \int\frac{\d^2\bperp{r}}{|\bperp{r}|^4}\,
  \sin^2
  \frac{
    m\omega_{\rm GV}\Phi
  }{
    E_{\rm GV}
  }
  \, ,
\end{align}
which is Eq.~(19) of ref.~\cite{Gruzinov:2014moa}, once their alternative definition of $\Phi$ is taken into account.

\clearpage

\appendix
\begin{widetext}
\section*{Supplemental Material}

\sec{Limiting behaviour of the result}
To obtain the asymptotic and near-crossing behaviour of the waveform, we must study the limits of the integral:
\begin{align}
  \label{eq:the-integral}
  \mathcal{I}_s(\lambda;u,n)
  =
  -
  \frac2{\pi n^{-}}
  \int\d^{2}\bperp{r}\,
  \frac{(\bperp{\varepsilon}\!\cdot\bperp{r})^{2}}{|\bperp{r}|^{4}}
  \Bigg[
    g\bigg(
      \frac{t(\lambda;\bperp{r})}{
        \sqrt{t^2(\lambda;\bperp{r})+\bperp{r}^2}
      }
    \bigg)
    -
    g\bigg(
      \frac{t(0;\bperp{r})}{
        \sqrt{t^2(0;\bperp{r})+\bperp{r}^2}
      }
    \bigg)
  \Bigg]
  \, ,
\end{align}
which was defined in \eqn{eq:result} and where $t(\lambda;\bperp{r})$ and $t(0;\bperp{r})$ were given in \eqn{eq:t_def}.
Throughout this section, we set $|\bperp{b}|=1$, unless stated otherwise.

We begin with the near-crossing limit, $u\to0$, in which the leading behaviour of the waveform will turn out to be
\begin{align}
  \label{eq:small-u-lim}
  h_s(u,n)
  \sim
  Gm\Big[
    \Delta h_s
    \theta(u)
    -
    \tfrac12\Delta h_s
    \operatorname{sgn}u
    +
    \mathcal{I}_s^{\rm (f)}
  \Big]
  =
  Gm
  \Big[
    \tfrac12
    \Delta h_s
    +
    \mathcal{I}_s^{\rm (f)}
  \Big]
\end{align}
with $\mathcal{I}_s^{\rm (f)}$ a $u$-independent constant, rendering the waveform continuous over the crossing at $u=0$.

In the limit $u\to 0$, the integral has two regions
\begin{align}
  \label{eq:crossing-regions}
  \text{(near)}\quad:\quad\bperp{r}\sim |u|
  \, ,
  \hspace{2cm}
  \text{(far)}\quad:\quad\bperp{r}\sim 1
  \, ,
\end{align}
with the near region contributing the $-\frac12\Delta h_s\operatorname{sgn}u$ and the far region the constant $\mathcal{I}_s^{\rm (f)}$ of \eqn{eq:small-u-lim}.
Let us consider first how to arrive at the near region leading-order result.
We use the split of \eqn{eq:I-split}.
For $\bperp{r}\sim|u|$, the function $\Phi$ of \eqn{eq:split} vanishes quadratically. By \eqn{eq:t-shift}, we thus have $t(\lambda;\bperp{r})=s(\bperp{r},\bperp{n}')$ at leading order, with $s$ defined in \eqn{eq:J-def}, and the second term of \eqn{eq:I-split} drops out.
This yields the region integral
\begin{align}
  \mathcal{I}_s^{\rm (n)}
  =
  \frac2{\pi n^-}\big[J(\bperp{n})-J(\bperp{n}')\big]
  \, ,
\end{align}
with $J(\bperp{m})$ of \eqn{eq:J-def}.
We will use a differential equation to solve for $J(\bperp{m})$.
Namely, using \eqn{eq:g-der}, we find that
\begin{align}
  \label{eq:J-der}
  \partial_{u}
  J(\bperp{m})
  =
  \frac1{n^-}
  \int\d^2\bperp{r}\,
  \frac{
    3(\bperp{\varepsilon}\!\cdot\bperp{r})^2
  }{(
    s^2(\bperp{r},\bperp{m})
    +
    \bperp{r}^2
  )^\frac52}
  \, ,
\end{align}
which can be rewritten as
\begin{align}
  \label{eq:crazy-intermediate}
  \partial_{u}
  J(\bperp{m})
  &=
  \frac1{n^-}
  \int\d^2\bperp{r}\,
  \big[
    \bperp{\varepsilon}\!\cdot
    \big(
      \nabla
      -
      \bperp{m}\partial_u
    \big)
  \big]^2
  \big(s^2(\bperp{r},\bperp{m})+\bperp{r}^2\big)^{-\frac12}
  =
  \frac{(\bperp{\varepsilon}\!\cdot\bperp{m})^2}{n^-}
  \int\d^2\bperp{r}\,
  \partial_{u}^2
  \big(s^2(\bperp{r},\bperp{m})+\bperp{r}^2\big)^{-\frac12}
  \, ,
\end{align}
where $\nabla$ signifies the gradient with respect to $\bperp{r}$.
In the first equality we used that $\bperp{\varepsilon}^2=0$, and in the second we expanded the square and dropped the terms containing $\nabla$, which are total derivatives and thus integrate to zero.
At this point, let us make the observation that
\begin{align}
  \Big[(n^-)^2\partial_{u}^2+(\nabla-\bperp{m}\partial_{u})^2\Big]
  \big(s^2(\bperp{r},\bperp{m})+\bperp{r}^2\big)^{-\frac12}
  =
  -4\pi n^-
  \delta(u)
  \delta^{(2)}(\bperp{r})
  \, .
\end{align}
Integrating the above equation over $\bperp{r}$ and performing a similar trick as in \eqn{eq:crazy-intermediate} yields \eqn{eq:what-is-J-der}.
We thus find
\begin{align}
  J(\bperp{m})
  =
  -4\pi\frac{
    (\bperp{\varepsilon}\!\cdot\bperp{m})^2
  }{
    (n^-)^2
    +
    \bperp{m}^2
  }\theta(u)
  +
  C
  \, ,
\end{align}
where $C$ is an integration constant.
To determine it and thereby bring the computation over the finish line, we exploit that $J(\bperp{m})\big|_{u\to-u}=-J(\bperp{m})$.
In the end, we find
\begin{align}
  J(\bperp{m})
  =
  -2\pi\frac{
    (\bperp{\varepsilon}\!\cdot\bperp{m})^2
  }{
    (n^-)^2
    +
    \bperp{m}^2
  }\operatorname{sgn}u
  \, ,
\end{align}
which, compared with \eqn{eq:memory-J}, gives
\begin{align}
  \mathcal{I}_s^{\rm (n)}
  =
  -\tfrac12\Delta h_s
  \operatorname{sgn}u
  \, .
\end{align}

In the far region ($\bperp{r}\sim 1$), we have
\begin{align}
  t(0;\bperp{r})
  =
  \frac{\bperp{n}\!\cdot\bperp{r}}{n^-}
  \, ,
  \hspace{2cm}
  t(\lambda;\bperp{r})
  =
  \frac{\bperp{n}\!\cdot\bperp{r}}{n^-}
  +
  \lambda|\bperp{b}|\log(\bperp{r}\!+\bperp{b})^2
  \, .
\end{align}
This leaves the leading-order contribution from the far region $\mathcal{I}^{\rm (f)}_s$ independent of $u$, so we refrain from computing it as our goal was merely to demonstrate continuity of the waveform across the shockwave.

In the limit $|u|\to\infty$, the integral possesses the same regions as in \eqn{eq:crossing-regions}, but (clearly) with the roles reversed:
\begin{align}
  \label{eq:early-late-regions}
  {\rm (far')}\quad:\quad\bperp{r}\sim |u|
  \, ,
  \hspace{2cm}
  {\rm (near')}\quad:\quad\bperp{r}\sim 1
  \, .
\end{align}
Expanding \eqn{eq:the-integral} in the near$'$ region, where both $t(\lambda;\bperp{r})$ and $t(0;\bperp{r})$ are dominated by the term $u/n^-$, we find that the integral is scaleless.
Next, upon expanding \eqn{eq:the-integral} in the far$'$ region, we obtain
\begin{align}
  \label{eq:LO-early}
  \mathcal{I}^{\rm (f')}_s
  =
  -
  \frac{12GE}{\pi n^-}
  \int\d^2\bperp{r}\,
  \frac{
    (\bperp{\varepsilon}\!\cdot\bperp{r})^2
  }{\big[
    t^2(0;\bperp{r})
    +
    \bperp{r}^2
  \big]^\frac52}
  \bigg(
    \log u^2
    +
    \log\frac{\bperp{r}^2}{u^2}
  \bigg)
  =
  -
  \frac{
    8GE
  }\pi
  \frac{
    J(\bperp{n})
  }{u}
  =
  \frac{8G(P\cdot n)}{|u|}
  \frac{(\varepsilon\cdot v)^2}{n\cdot v}
  \, .
\end{align}
The term proportional to $\log u^2$ vanishes (for $u\neq0$) by virtue of Eqs.~\eqref{eq:J-der} and~\eqref{eq:what-is-J-der} with $\bperp{m}=\bperp{n}$.
The remaining term, being proportional to $|u|^{-1}$, is subleading with respect to the memory.
The evaluation of this integral follows much the same ideas used above, so we will not dwell on it; suffice it to say that we write a differential equation for it and relate it to $\partial_{u}J(\bperp{n})$, which is known from \eqn{eq:what-is-J-der}.
We have checked that the expression in \eqn{eq:LO-early} agrees with the sub-leading soft terms of \cite{Alessio:2024onn,Karan:2026jzs}.

\sec{PM expansion}
Here we present the PM expansion of the waveform of \eqn{eq:result} at fixed $u$.
Its dependence on $G$ resides in two places: in the outgoing velocity $v_{\infty}^{\mu}$ entering the memory term $\Delta h_s$ of \eqn{eq:deltah}, and in the logarithm in $t(\lambda;\bperp{r})$ of \eqn{eq:t_def} entering the integral $\mathcal{I}_s(\lambda;u,n)$ of \eqn{eq:the-integral}.
We treat the two in turn.
For the memory contribution, inserting \eqn{eq:DtH_data} into \eqn{eq:deltah} using \eqn{eq:gauge-conds}, one finds
\begin{align}
  \label{eq:memory_explicit}
  Gm\Delta h_s
  =
  -
  4Gm\Bigg[
    \frac{\big[
      (\bperp{\varepsilon}\!\cdot\bperp{n})/n^-
      +
      4GE(\bperp{\varepsilon}\!\cdot\bperp{b})/\bperp{b}^2
    \big]^2}{
      1
      +
      4GE(\bperp{n}\!\cdot\bperp{b})/\bperp{b}^2\!+8G^2E^2n^-/\bperp{b}^2
    }
    -
    \frac{
      (\bperp{\varepsilon}\!\cdot\bperp{n})^2
    }{(n^-)^2}
  \Bigg]
  \, ,
\end{align}
whose expansion in $G$ is immediate.

The non-trivial $G$-dependence thus resides in the integral $\mathcal{I}_s(\lambda;u,n)$.
There, the two $g$-functions differ only in their arguments, with $t(\lambda;\bperp{r})$ and $t(0;\bperp{r})$ separated by the logarithmic shift $\lambda|\bperp{b}|\log[(\bperp{r}\!+\bperp{b})^2/\bperp{b}^2]$ of \eqn{eq:t_def}.
The expansion in $G$ therefore amounts to a Taylor expansion of $g$ about $t(0;\bperp{r})$.
As $t(0;\bperp{r})$ depends only linearly on $u$, through $u/n^{-}$, we may trade the derivatives with respect to $t$ for derivatives with respect to $u$ and pull them out of the integral.
We do so for all but one of them and let the remaining derivative act on $g$, which by \eqn{eq:g-der} removes the factor $|\bperp{r}|^{-4}$ and leaves an algebraic integrand.
This yields the PM expansion to all orders as
\begin{align}
  \label{eq:PM_general}
  \mathcal{I}_s(\lambda;u,n)
  =
  -
  \sum_{k\geq1}
  \frac{12G^{k}E^k}{\pi n^-}
  \frac{(2n^-)^{k-1}}{k!}
  \partial_{u}^{k-1}
  \int\d^2\bperp{r}\,
  \frac{
    (\bperp{\varepsilon}\!\cdot\bperp{r})^2
  }{(
    t^2(0;\bperp{r})
    +
    \bperp{r}^2
  )^\frac52}
  \log^k\frac{(\bperp{r}\!+\bperp{b})^2}{\bperp{b}^2}
  \, .
\end{align}
The logarithms may be generated by trading the logarithm for an expansion of a fractional power,
\begin{align}
  \label{eq:PM_generating}
  \int\d^2\bperp{r}\,
  \frac{
    (\bperp{\varepsilon}\!\cdot\bperp{r})^2
  }{(
    t^2(0;\bperp{r})
    +
    \bperp{r}^2
  )^\frac52}
  \log^k\frac{(\bperp{r}\!+\bperp{b})^2}{\bperp{b}^2}
  =
  (-1)^k\!\!
  \left.\frac{\d^k}{\d\eta^k}
  \int\d^2\bperp{r}\,
  \frac{
    (\bperp{\varepsilon}\!\cdot\bperp{r})^2
  }{(
    t^2(0;\bperp{r})
    +
    \bperp{r}^2
  )^\frac52}
  \left(\frac{\bperp{b}^2}{(\bperp{r}\!+\bperp{b})^2}\right)^\eta
  \right|_{\eta=0}
  \, .
\end{align}
The resulting integral has two denominator structures, $t^2(0;\bperp{r})+\bperp{r}^2$ and $(\bperp{r}\!+\bperp{b})^2$, which we combine by introducing a Feynman parameter $\alpha$, as in the first equality of \eqn{eq:NLO_generating} below.
Recalling that $t(0;\bperp{r})= (u+\bperp{n}\!\cdot\bperp{r})/n^-$, the denominator is quadratic in $\bperp{r}$, so that, upon completing the square, the integration over $\bperp{r}$ is elementary. Integrating by parts in $\alpha$ such that, for $\eta\to0$, it has only simple poles and square-root singularities, we find
\begin{align}
  &\int\d^2\bperp r\,
  \frac{
    (\boldsymbol{\varepsilon}_\perp\cdot\bperp r)^2
  }{
    (t^2(0;\bperp{r})+\bperp r^2)^{\frac{5}{2}}}
  \left[\frac{\bperp b^2}{(\bperp r+\bperp b)^2}\right]^\eta
  \nn \\
  &=
  \frac{\Gamma(\sfrac52+\eta)}{\Gamma(\sfrac52)\Gamma(\eta)}
  \int_0^1\d\alpha\,\alpha^{\frac32}(1-\alpha)^{\eta-1}
  \int\d^2\bperp{r}\,
  \frac{(\bperp{b}^2)^\eta\,(\bperp{\varepsilon}\!\cdot\bperp{r})^2}{\big[\alpha\big(t^2(0;\bperp{r})+\bperp{r}^2\big)+(1-\alpha)(\bperp{r}\!+\bperp{b})^2\big]^{\frac52+\eta}}
  \nn\\
  &
  = \frac{2\pi}{3}\,\frac{2\eta^2}{1+2\eta}\,\frac{\Gamma(\tfrac{3}{2}+\eta)}{\Gamma(\tfrac{3}{2})\Gamma(1+\eta)}\,\frac{(n^-\bperp b^2)^\eta}{|\bperp b\times\bperp n|^{3+2\eta}(r_+-r_-)^2}
        \int_0^1\frac{\d\alpha}{\big((r_+-\alpha)(\alpha-r_-)\big)^{\frac{1}{2}+\eta}}
  \nn\\
  &\qquad
        \times\Bigg(
          c_{0}\,\frac{(1-\alpha)^\eta(n^-+n^+\alpha)^\eta}{\alpha^\eta} + c_{1}\,\frac{(1-\alpha)^\eta(n^-+n^+\alpha)^\eta}{\alpha^{1+\eta}}
        +
        (c_{1}+c_{0})\,\frac{(n^-+n^+\alpha)^\eta}{\alpha^\eta(1-\alpha)^{1-\eta}}
          \nn\\
  &\qquad \qquad + (n^-c_{0}-n^+c_{1})\,\frac{(1-\alpha)^\eta}{\alpha^\eta(n^-+n^+\alpha)^{1-\eta}}
        +
        \frac{(r_+-r_-)^2\,|\bperp b\times\bperp n|^2\,(\boldsymbol{\varepsilon}_\perp\cdot\bperp n)^2\,\alpha^{2-\eta}}{(1-\alpha)^{1-\eta}(n^-+n^+\alpha)^{1-\eta}} \Bigg)\,,
  \label{eq:NLO_generating}
\end{align}
where we have introduced the functions $c_{1}$, $c_{0}$ and $r_\pm$ as
\begin{subequations}\label{eq:A_i_r_pm_defs}
    \begin{align}
        c_{1} &= n^-\Big[(n^-)^2\,(2r_+r_- - r_+ - r_-)(\boldsymbol{\varepsilon}_\perp\cdot\bperp b)^2 - 2r_+r_-\,(\boldsymbol{\varepsilon}_\perp\cdot\bperp n)\big(2u(\boldsymbol{\varepsilon}_\perp\cdot\bperp b) - \bperp b^2(\boldsymbol{\varepsilon}_\perp\cdot\bperp n)\big)\Big]\,, \\
        c_{0} &= n^-\Big[(n^-)^2\,(2 - r_+ - r_-)(\boldsymbol{\varepsilon}_\perp\cdot\bperp b)^2 + (r_+ + r_-)\,(\boldsymbol{\varepsilon}_\perp\cdot\bperp n)\big(2u(\boldsymbol{\varepsilon}_\perp\cdot\bperp b) - \bperp b^2(\boldsymbol{\varepsilon}_\perp\cdot\bperp n)\big)\Big]\,, \\
        r_\pm &= 1 + \frac{\bperp b\cdot(u\bperp n - n^-\bperp b) \pm |\bperp b|\,|n^-\bperp b - u\bperp n|}{|\bperp b\times\bperp n|^2}\,, 
        \qquad r_+ \geq 1\,, \quad r_- \leq 0\,.
    \end{align}
\end{subequations}
Equation~\eqref{eq:NLO_generating} generates all orders of the PM series by expanding about $\eta=0$. As an exact function of $\eta$, \eqn{eq:NLO_generating} is a sum of five terms, each proportional to
\begin{equation}
  \mathcal F^{(3)}(a,b_1,b_2,b_3,c;\,-\sfrac{n^+}{n^-},r_+^{-1},r_-^{-1})
=
\frac{\Gamma(c)}{\Gamma(a)\Gamma(c-a)}
\int_0^1\!\!\d\alpha\,\alpha^{a-1}(1-\alpha)^{c-a-1}\Big(1+\frac{n^+}{n^-}\alpha\Big)^{-b_1}(1-r_+^{-1}\alpha)^{-b_2}(1-r_-^{-1}\alpha)^{-b_3},
\end{equation}
with exponents $a,b_i,c$ dependent on $\eta$. We recognise in these integrals the definition of a Lauricella hypergeometric function $\mathcal F^{(3)}$ of three variables $\{-n^+/n^-,\,r_+^{-1},\,r_-^{-1}\}$. Interestingly, Lauricella hypergeometrics appear also in the PM-PN expanded massive waveform of \cite{Kavanagh:2026ivj}. The $\eta$-expansion of these functions in terms of multiple polylogarithms (MPLs) is well understood when all exponents reduce to integers at $\eta=0$ \cite{Bera:2023pyz,Bezuglov:2025msm,Banik:2026cfo}. Here, however, $b_2=b_3=\tfrac12+\eta$ are half-integer, and for such exponents the available tools provide the expansion only numerically. Analytical evaluation requires additional rationalisation of the integrand to reveal the MPL structure. We thus find it most convenient to work directly with the integral representation of \eqn{eq:NLO_generating}.

We wish to expand the integrand in $\eta$ before integrating over $\alpha$. This is obstructed by the presence of endpoint singularities regulated only by $\eta$. Consequently, the singular pieces are subtracted from the integrand before expanding, adding back the subtracted terms as explicitly evaluated integrals.
The integrand of \eqn{eq:NLO_generating} has poles at $\alpha=0$, $\alpha=1$, $\alpha=-n^+/n^-$, $\alpha=r_-$ and $\alpha=r_+$. The first two poles are explicit endpoint-singularities. The third and fourth poles, $\alpha=r_-<0$ and $\alpha=-n^+/n^-<0$, both lie outside the integration range for $\theta\ne0$ and hence do not contribute to the singular behaviour at the endpoints. The last pole, $\alpha=r_+\geq 1$, approaches the upper integration limit $r_+\rightarrow1$ only when $u\rightarrow0$. We assume $u\ne0$ such that this pole, too, lies outside the limits of integration. After integration, the final waveform may be continued to $u\rightarrow0^\pm$, separately from below and above, on account that it is finite in this limit. In summary our integral has two end-point singularities, at $\alpha=0$ and $\alpha=1$. Near $\alpha=1$ the integrand behaves as
\begin{align}
  f_1(\alpha)=
        \frac{2^\eta(c_{1}+c_{0})
        +
        2^{\eta-1}(r_+-r_-)^2
        |\bperp b\times\bperp n|^2
        (\boldsymbol{\varepsilon}_\perp\cdot\bperp n)^2
        }{\alpha^{1+\eta}(1-\alpha)^{1-\eta}(r_+-1)^{\frac{1}{2}+\eta}(1-r_-)^{\frac{1}{2}+\eta}} + O\big((1-\alpha)^{\eta}\big)
  \, .
\end{align}
while near $\alpha=0$ it behaves as
\begin{equation}
  f_0(\alpha)=
   \begin{aligned}[t]
        \frac{c_{1}(n^-)^\eta}{\alpha^{1+\eta}(1-\alpha)^{1-\eta}|r_+r_-|^{\frac{1}{2}+\eta}}
        +\mathcal O(\alpha^{\eta}) \ .
    \end{aligned}
\end{equation}
Since both are simple poles when $\eta=0$, we subtract $(1-\alpha)f_0(\alpha)+\alpha f_1(\alpha)$ from the integrand in \eqn{eq:NLO_generating} and add it back integrated, using
\begin{align}\label{eq:endpoint_singularity}
\int_0^1\d\alpha\,\frac{1}{\alpha^{1+\eta}(1-\alpha)^{-\eta}}
=-\pi  \csc (\pi  \eta )
\, \qquad
\int_0^1\d\alpha\,\frac{1}{
  \alpha^{\eta}
  (1-\alpha)^{1-\eta}
  }
=\pi  \csc (\pi  \eta )
\, ,
\end{align}
for $(1-\alpha)f_0$ and $\alpha f_1$ respectively. Their $\eta$-expansion is trivial and yields powers of $\pi$ with rational coefficients, and the leading contribution goes like $1/\eta$. After subtraction, the remaining integral of \eqn{eq:NLO_generating} is finite in $\eta$. Its integrand may therefore be expanded in $\eta$ before being integrated.

The remaining, finite-in-$\eta$ contribution to \eqn{eq:NLO_generating} evaluates at $n$PM order to multiple polylogarithms (MPLs) up to weight $n-2$, as we will now explain. The MPL structure becomes manifest upon rationalising the square root \\$[(r_+-\alpha)(\alpha-r_-)]^{1/2}$ appearing in \eqn{eq:NLO_generating}.
To this end, we change variables $\alpha\rightarrow\beta$ with
\begin{equation}
  \alpha(\beta)=\frac{(1-x_1)(1-x_3^2/x_1)\,\beta}{(1-x_1\beta)(1-x_3^2\beta/x_1)}\, ,
\end{equation}
with parameters $x_i$ to be defined shortly in \eqn{eq:x_i_def}.
This maps $0\leq\alpha\leq1$ onto $0\leq\beta\leq1$ and rationalises the square-root
\begin{equation}
  [(r_+-\alpha)(\alpha-r_-)]^{1/2} = \frac{(1-x_3\beta) (1+x_3\beta) \sqrt{r_+|r_-|}}{(1-x_1\beta) (1-x_3^2/x_1\beta) }\,.
\end{equation}
The integrand of \eqn{eq:NLO_generating} then takes the schematic form
\begin{equation}\label{eq:rationalised_integral}
  \int_0^1\!\d\beta\,
  \beta ^{y_1} \big(1-\beta \big)^{y_2}
  \Big[\big(1-x_3\beta\big)\big(1+x_3\beta\big)\Big]^{y_3}
  \Big[\big(1-x_1\beta\big)\big(1-\frac{x_3^2}{x_1}\beta\big)\Big]^{y_4}
  \Big[\big(1-x_2\beta\big)\big(1-\frac{x_3^2}{x_2}\beta\big)\Big]^{y_5}
  \big(1-x_3^2\beta\big)^{y_6}
\end{equation}
expressed in terms of nine letters $\beta, (1-\beta),(1-f(x_i)\beta)$ all raised to integer powers $y_i$ when $\eta=0$. All letters are strictly non-negative, meaning the branch-cut of $(1-f(x)\beta)^{y}$ may be placed along the negative real axis and powers $y_i$ distributed over each letter. The parameters $x_i$ read
\begin{subequations}
\begin{align}\label{eq:x_i_def}
  x_1&=\frac{|u| - s + \i |\bperp b\times\bperp n|}{|u| + s + \i |\bperp b\times\bperp n|}, \qquad x_3=\sqrt{x_1x_1^*}= \sqrt{\frac{(|u|-s)^2+|\bperp b\times \bperp n|^2}{(|u|+s)^2+|\bperp b\times \bperp n|^2}}\ ,
\end{align}
\begin{equation}
    x_2 = \frac{\sqrt{\left(\bperp{n}^2 + (n^-)^2\right)\left(\bperp{n}^2 s^2 - (n^-)^2 |\bperp b\times\bperp n|^2\right) - \bperp{n}^2 (n^-)^2 u^2} + (n^-)^2 |u| - \left(\bperp{n}^2 + (n^-)^2\right) s}{\sqrt{\left(\bperp{n}^2 + (n^-)^2\right)\left(\bperp{n}^2 s^2 - (n^-)^2 |\bperp b\times\bperp n|^2\right) - \bperp{n}^2 (n^-)^2 u^2} + (n^-)^2 |u| + \left(\bperp{n}^2 + (n^-)^2\right) s}\ ,
\end{equation}
with
\begin{equation}
    s = \sqrt{(n^-)^2\, \bperp{b}^2 + \left(u - \bperp{b}\cdot\bperp{n}\right)^2}\ .
\end{equation}
\end{subequations}
The rationalised, endpoint-subtracted integrals of \eqn{eq:NLO_generating} now have the structure
\begin{align}\label{eq:NLO_generating_recap}
  \int&\d^2\bperp{r}\,
  \frac{
    (\bperp{\varepsilon}\!\cdot\bperp{r})^2
  }{(
    t^2(0;\bperp{r})
    +
    \bperp{r}^2
  )^\frac52}
  \bigg[
    \frac{\bperp{b}^2}{(\bperp{r}\!+\bperp{b})^2}
  \bigg]^\eta
  \sim
  \frac{2\pi}{3}
  \frac{2\eta^2}{1+2\eta}
  \frac{\Gamma(\sfrac{3}{2}+\eta)}{\Gamma(\sfrac{3}{2})\Gamma(1+\eta)}
  \frac{(n^-\bperp{b}^2)^\eta}{|\bperp b\times\bperp n|^{3+2\eta}(r_+-r_-)^2}\\\nn
  &\times
  \int_0^1\!\d\beta\,
  \beta ^{y_1} \big(1-\beta \big)^{y_2}
  \Big[\big(1-x_3\beta\big)\big(1+x_3\beta\big)\Big]^{y_3}
  \Big[\big(1-x_1\beta\big)\big(1-\frac{x_3^2}{x_1}\beta\big)\Big]^{y_4}
  \Big[\big(1-x_2\beta\big)\big(1-\frac{x_3^2}{x_2}\beta\big)\Big]^{y_5}
  \big(1-x_3^2\beta\big)^{y_6}\ .
\end{align}
for a collection of $\eta$-dependent exponents $y_i$. These reduce to integers $y_i\geq-1$ at $\eta=0$, leaving an integrand with at most simple poles. Now, expanding the integral exponents in $\eta$, the order $\eta^{n-1}$ term is an MPL of weight $n$; an integral $\int_0^1\d\beta$ over a rational function with simple poles multiplied by $n-1$ factors of logarithms in the aforementioned letters. Assigning weight $-1$ to $\eta$ and taking into account the $\sim\eta^2$ prefactor of the first line, the $\eta^{n-1}$ expansion-coefficient of \eqn{eq:NLO_generating_recap} thus has weight $n-2$. This $\eta^{n-1}$ coefficient contributes to the waveform at $n$PM, through Eqs. \eqref{eq:PM_general} and \eqref{eq:PM_generating}. We therefore conclude that the $n$PM waveform is expressed in terms of MPLs of at most weight $n-2$ with nine possible letters \begin{equation}\{
  \beta,\,
  \big(1-\beta \big),\,
  \big(1-x_3\beta\big),\,\big(1+x_3\beta\big),\,
  \big(1-x_1\beta\big),\,
  \big(1-\frac{x_3^2}{x_1}\beta\big),\,
  \big(1-x_2\beta\big),\,
  \big(1-\frac{x_3^2}{x_2}\beta\big),\,
  \big(1-x_3^2\beta\big)
  \}\, . \end{equation}
The analytical waveform up to 4PM, or NNLO, is presented below. In practice, at very high PM orders, the PM waveform is evaluated most efficiently by numerically integrating the $\eta$-expanded integrand of \eqn{eq:NLO_generating}, as illustrated up to 25PM in \Fig{fig:err_map}.

\sec{Leading-order waveform}
Let us evaluate the leading term of \eqn{eq:PM_general}, i.e., the waveform at 2PM order, explicitly. For this we need the $\mathcal{O}(\eta)$ term of the right-hand side of \eqn{eq:NLO_generating}. Here the $\alpha$-integrals come with a $\sim\eta^2$ prefactor, and so only the endpoint singular $\sim1/\eta$ pieces from \eqn{eq:endpoint_singularity} contribute at $\mathcal O(\eta)$. The leading-order waveform thus reads
\be\label{eq:LO_waveform}
Gm\mathcal{I}_s(\lambda;u,n)\Big|_{\rm 2PM}=\frac{8G^{2}mE}{n^{-}}
\frac{\rho(\rho+\text{sgn}(u) t_{0})(\bperp{\varepsilon}\!\cdot\bperp{n})^{2}
+\text{sgn}(u)2\rho(\bperp{\varepsilon}\!\cdot\bperp{n})(\bperp{\varepsilon}\!\cdot\bperp{b})
+n^{-}(\bperp{\varepsilon}\!\cdot\bperp{b})^{2}}
{\rho(\rho+\text{sgn}(u)t_{0})(\rho-\text{sgn}(u)t_{0}+|u|)}\, ,
\ee
where $t_{0}=(u-\bperp{n}\!\cdot\bperp{b})/n^{-}$ is the time at which a signal has to
leave the massless particle in order to reach the observer at the retarded time $u$, with the collision taking
place at $t=0$, and $\rho=\sqrt{t_{0}^{2}+\bperp{b}^{2}}$ and is the distance between the two bodies at this time. For the polarisation of positive helicity
one has $\bperp{\varepsilon}\!\cdot\bperp{n}=-\sin\theta/\sqrt{2}$ and
$\bperp{\varepsilon}\!\cdot\bperp{b}=-|\bperp{b}|\euler^{\I\phi}/\sqrt{2}$, with $\phi$ the angle between $\bperp{b}$
and $\bperp{n}$, such that $h_{s}=h_{+}+\I h_{\times}$, whereas the opposite helicity follows by complex conjugation.
Note that \eqn{eq:LO_waveform} is algebraic and jumps at $u=0$. This jump is compensated by the memory term, so
that the full waveform is continuous at this order. We have checked \eqn{eq:LO_waveform} also against the 2PM waveform obtained in momentum space computed via an explicit Feynman diagrammatic construction.

\sec{Next-to-leading-order waveform}
We now need to expand  \eqn{eq:NLO_generating} to second order in $\eta$. Both end-point and $\eta$-finite parts of \eqn{eq:NLO_generating} contribute at this order. In order to display the waveform we
introduce the vector $\bperp c$ and the three variables $x,y,z$:
\be\label{eq:LO_coefficients}
\bperp{c}^\mu=n^{-}\bperp{b}^\mu\!-u\bperp{n}^\mu\, ,\qquad
x=\frac{\rho-\text{sgn}(u) t_{0}+|u|}{2\rho}\, ,\qquad
y=\frac{\rho+\text{sgn}(u) t_{0}}{2\rho}\, ,\qquad
z=\frac{n^{-}\rho+|u|+\i\,\text{sgn}(u)|\bperp{b}|\sin\theta\sin\phi}{2n^{-}\rho}\, .
\ee
Here $x$ and $y$ take values between zero and one, and $z$ is given for the polarisation of positive helicity, complex conjugation of which produces the negative helicity counterpart. The waveform then reads
\begin{align}\label{eq:NLO_waveform}
Gm\mathcal{I}_s(\lambda;u,n)\Big|_{\text{3PM}}&=2n^{-}GE\frac{\partial}{\partial u}\Bigg\{
Gm\mathcal{I}_s(\lambda;u,n)\Big|_{\text{2PM}}\log\frac{n^{-}}{2xy^{2}(1-y)}\\
&\qquad-4\,\text{sgn}(u)G^{2}mE(\bperp{\varepsilon}\!\cdot\bperp{n})\bigg[
\frac{2(n^{-})^{2}(\bperp{\varepsilon}\!\cdot\bperp{c})}{(1+\cos\theta)\bperp{c}^{2}}\log(xz)
-\frac{8(\bperp{\varepsilon}\!\cdot\bperp{b})}{n^{-}(1+\cos\theta)\bperp{b}^{2}}\log(y\bar z)\nn\\
&\hspace{4.2cm}+\frac{2\big[2(\bperp{n}\!\cdot\bperp{c})(\bperp{\varepsilon}\!\cdot\bperp{n})
-\bperp{n}^{2}(\bperp{\varepsilon}\!\cdot\bperp{c})\big]}{n^{-}\bperp{c}^{2}}\log(x\bar z)\bigg]\Bigg\}\, ,\nn
\end{align}
where the first term contains the leading-order waveform of \eqn{eq:LO_waveform} and $\bar z$ is the complex conjugate
of $z$. Expectedly the waveform involves functions of at most transcendental weight one. Note that the first logarithm multiplies the 2PM waveform. Again, we checked the waveform against an explicit momentum space based Feynman diagrammatic evaluation.

\sec{Next-to-next-to-leading-order waveform}
Finally we display the 4PM waveform, generated by the $\mathcal O(\eta^3)$ term of \eqn{eq:NLO_generating}. It reads
\begin{align}\label{eq:NNLO_waveform}
Gm\mathcal{I}_s(\lambda;u,n)\Big|_{\text{4PM}}&=2(n^{-})^{2}G^{2}E^{2}\frac{\partial^{2}}{\partial u^{2}}\bigg\{
Gm\mathcal{I}_s(\lambda;u,n)\Big|_{\text{2PM}}\mathcal{W}_1\\
&\qquad-4\,\text{sgn}(u)G^{2}mE(\bperp{\varepsilon}\!\cdot\bperp{n})\Big[
  \begin{aligned}[t]
  &\frac{2(n^{-})^{2}(\bperp{\varepsilon}\!\cdot\bperp{c})}{(1+\cos\theta)\bperp{c}^{2}}
  \mathcal{W}_2(x,z,B)
  -\frac{8(\bperp{\varepsilon}\!\cdot\bperp{b})}{n^{-}(1+\cos\theta)\bperp{b}^{2}}\mathcal{W}_2(\bar z,y,1-B)
  \\
  &-\frac{2\big[2(\bperp{n}\!\cdot\bperp{c})(\bperp{\varepsilon}\!\cdot\bperp{n})
-\bperp{n}^{2}(\bperp{\varepsilon}\!\cdot\bperp{c})\big]}{n^{-}\bperp{c}^{2}}\mathcal{W}_{3}\Big]\bigg\}\, .\nn
  \end{aligned}
\end{align}
We have introduced variables
\begin{align}\label{eq:NNLO_coefficients}
A&=\log\frac{n^{-}}{2xy^{2}(1-y)}\, ,\qquad
B=\frac{2x-n^{-}z}{1+\cos\theta}\, ,
\end{align}
together with three functions of transcendental weight two
\begin{align}\label{eq:NNLO_weights}
\mathcal{W}_1&=A^{2}+\frac{2\pi^{2}}{3}
+2\Big[\Li_{2}\Big(1-\frac{1}{x}\Big)+\Li_{2}\Big(1-\frac{1}{y}\Big)
+\Li_{2}\Big(1-\frac{1}{z}\Big)+\Li_{2}\Big(1-\frac{1}{\bar z}\Big)\Big]\, ,\nn\\
\mathcal{W}_2(\xi_{1},\xi_{2},q)&=\log(\xi_{1}\xi_{2})\Big[2A+\log(\xi_{1}\xi_{2})+2\log(1-q)\Big]+\log^{2}\xi_{1}+\log^{2}\xi_{2}
+4\Li_{2}(q)-2\Li_{2}\Big(\frac{q}{\xi_{1}}\Big)-2\Li_{2}\Big(\frac{q}{\xi_{2}}\Big)\, ,\\
\mathcal{W}_{3}&=-\log(x\bar z)\Big[2A+\log(x\bar z)\Big]-\log^{2}x-\log^{2}\bar z
+2\Big[\Li_{2}\Big(1-\frac{1}{y}\Big)+\Li_{2}\Big(1-\frac{1}{z}\Big)+\Li_{2}(1-x)+\Li_{2}(1-\bar z)\Big]\nn\\
&\quad-2\Big[\Li_{2}\Big(1-\frac{\bar z}{y}\Big)+\Li_{2}\Big(1-\frac{n^{-}\bar z}{2y}\Big)\Big]\, ,\nn
\end{align}
written in terms of $x,y,\bperp c$ familiar from the 2PM result of \eqn{eq:LO_coefficients}.

\sec{Large-order behaviour and Borel summation}
The terms of \eqn{eq:result} depending on $v_{\infty}^{\mu}$ are rational in $G$, so that the non-trivial
$G$-dependence resides entirely in the logarithm of \eqn{eq:t_def}, which diverges at the centre of the
shockwave at $\bperp{x}=\bperp{b}\!+\bperp{r}=0$. In order to isolate this region, we introduce polar coordinates around
the centre, $\bperp{x}=|\bperp{b}|\euler^{-\frac{w}{2}}(\cos\psi,\sin\psi)$ with $w>0$, such that the logarithm
$\log(\bperp{x}^{2}/\bperp{b}^{2})$ turns into $-w$ and the measure into
$\d^{2}\bperp{x}=\sfrac{1}{2}\bperp{b}^{2}\euler^{-w}\d w\,\d\psi$. Apart from the logarithm the integrand of
\eqn{eq:result} is smooth at $\bperp{x}=0$, so that to leading order we may evaluate it at $\bperp{r}=-\bperp{b}$,
where $t(\lambda;\bperp{r})$ of \eqn{eq:t_def} takes the value $|\bperp{b}|(\hatt-\lambda w)$, where we remind that $\hatt=t(0;-\bperp{b})/|\bperp{b}|$. It
then no longer depends on the angle $\psi$, whose integration simply yields a factor of $2\pi$, and up to a term independent of $G$ the contribution of this region to the waveform takes the form
\be\label{eq:borel}
h_{s}\simeq-\frac{2Gm}{n^{-}}\frac{(\bperp{\varepsilon}\!\cdot\bperp{b})^{2}}{\bperp{b}^{2}}
\int_{0}^{\infty}\d w\,\euler^{-w}g\bigg(\frac{\hatt-\lambda w}{\sqrt{1+(\hatt-\lambda w)^{2}}}\bigg)\, .
\ee
In essence, \eqn{eq:borel} is a Borel--Laplace integral in $\lambda$, in which the Shapiro delay $\zeta=\lambda w$ (here in units of $|\bperp{b}|$), plays the role of the Borel variable.
The PM expansion amounts to a Taylor
expansion of $g$ in this delay about $\zeta=0$, whose coefficients are the derivatives of $g$ at $\hatt$, and as $\int_{0}^{\infty}\d w\,\euler^{-w}w^{k}=k!$ the PM coefficients grow
factorially.
The optimal order of truncation follows from the size of the coefficients at large $k$. In order to determine it we
use Darboux's method~\cite{Dunne:2025mye,henrici1991}, which relates the large-order behaviour of a Taylor series to
the singularities of the function being expanded.
By \eqn{eq:g-der}, the derivative of $g\big(\hatt/\sqrt{1+\hatt^{2}}\big)$ with respect to $\hatt$ is $3(1+\hatt^{2})^{-\frac52}$, and we therefore expand it around its singularities at $\hatt=\pm\I$, whose contributions are complex conjugates of each other. This yields for the term of order $\lambda^{k}$ of \eqn{eq:borel}, i.e.\ the $(k+1)$PM contribution to the waveform,
\be\label{eq:darboux}
h_s\big|_{\lambda^k}\sim \lambda^k \partial_{\hatt}^{k-1}(1+\hatt^{2})^{-\frac52}
\simeq \lambda^k \frac{\Gamma(k+\frac{3}{2})}{2^{\frac32}\Gamma(\frac{5}{2})(1+\hatt^{2})^{\frac{2k+3}{4}}}
\cos\!\Big[\frac{(k-1)\pi}{2}+\Big(k+\frac{3}{2}\Big)\arctan\hatt\Big]\, .
\ee
Hence, up to a $k$-independent and an oscillating factor, the term of order $\lambda^{k}$ is of size
$\Gamma(k+\sfrac{3}{2})\lambda^{k}/(1+\hatt^{2})^{\frac{k}{2}}$, and consecutive orders differ by the factor
$(k+\sfrac{3}{2})\lambda/(1+\hatt^{2})^{\frac12}$. Adding the next order improves the result as long as this factor is
smaller than one and worsens it afterwards. Optimal truncation therefore occurs at
$k_{\ast}\simeq(1+\hatt^{2})^{\frac12}/\lambda-\sfrac{3}{2}$, i.e., at the PM order $n_{\ast}=k_{\ast}+1$, and leaves an
exponentially small error of order $\euler^{-k_{\ast}}$ (up to powers of $k_\ast$), whereas for $|\hatt|\gg1$ the divergence only sets in at
orders $k\sim|\hatt|/\lambda$. Note that corrections to \eqn{eq:borel} arise from expanding the smooth part of the
integrand around $\bperp{x}=0$. Upon angular integration they come with additional powers of
$\bperp{x}^{2}=\bperp{b}^{2}\euler^{-w}$ and are therefore exponentially suppressed at large orders $k$, and the
remaining integration region $|\bperp{x}|>|\bperp{b}|$ of \eqn{eq:result} is subleading as well.

\clearpage
\newpage

\end{widetext}

\end{document}